\documentclass[11pt,letterpaper]{article}
\usepackage[margin=1in]{geometry}
\usepackage[T1]{fontenc}
\usepackage{lmodern}
\usepackage{amsmath,amssymb,amsthm,microtype,booktabs,array}
\usepackage{tikz}
\usepackage{titling}
\usepackage[hidelinks,pdfencoding=auto]{hyperref}
\hypersetup{pdftitle={Sharp Two-Cut Trade-offs and Three-Cut Separations for Restricted Partition Rank},
pdfauthor={Zetong Zhu, Jiankang Ren, Qianli Liu},
pdfsubject={Algebraic complexity and tensor decompositions},
pdfkeywords={partition rank, graph tensors, algebraic branching programs, asymptotic spectrum}}
\newtheorem{theorem}{Theorem}[section]
\numberwithin{equation}{section}
\newtheorem{proposition}[theorem]{Proposition}
\newtheorem{lemma}[theorem]{Lemma}
\newtheorem{corollary}[theorem]{Corollary}
\theoremstyle{definition}
\newtheorem{definition}[theorem]{Definition}
\newtheorem{conjecture}[theorem]{Conjecture}
\newcommand{\F}{\mathbb F}
\newcommand{\C}{\mathbb C}
\newcommand{\R}{\mathbb R}
\newcommand{\Z}{\mathbb Z}
\newcommand{\E}{\mathbb E}
\newcommand{\cJ}{\mathcal J}
\newcommand{\cI}{\mathcal I}
\newcommand{\cB}{\mathcal B}
\newcommand{\eps}{\varepsilon}
\newcommand{\bo}{\boxtimes}
\newcommand{\ip}[2]{\langle #1,#2\rangle}
\newcommand{\norm}[1]{\lVert #1\rVert}
\newcommand{\ind}{\mathbf 1}
\newcommand{\con}{\mathrm{con}}
\newcommand{\mix}{\mathrm{mix}}
\newcommand{\supp}{\operatorname{supp}}
\newcommand{\rk}{\operatorname{rank}}
\newcommand{\tr}{\operatorname{tr}}
\newcommand{\Var}{\operatorname{Var}}
\newcommand{\poly}{\operatorname{poly}}
\allowdisplaybreaks[1]
\newcommand{\HH}{\mathcal H}
\newcommand{\nat}{\mathsf h}
\newcommand{\wtw}{\widehat w}
\newcommand{\wtW}{\widehat W}
\newcommand{\wta}{\widehat a}
\pretitle{\centering\LARGE}
\posttitle{\par\vspace{.7em}}
\preauthor{\centering\large\begin{tabular}[t]{c}}
\postauthor{\end{tabular}\par\vspace{.25em}
  \normalsize Dalian University of Technology\par}
\predate{}\postdate{}
\DeclareRobustCommand{\authoremail}[1]{%
  \href{mailto:#1}{\textcolor[RGB]{12,55,111}{\small\texttt{#1}}}}
\title{Sharp Two-Cut Trade-offs and Three-Cut Separations\\ for Restricted Partition Rank}
\author{Zetong Zhu\\\authoremail{930937337@mail.dlut.edu.cn}
  \and Jiankang Ren\\\authoremail{rjk@dlut.edu.cn}
  \and Qianli Liu\\\authoremail{1781415302@mail.dlut.edu.cn}}
\date{}
\begin{document}
\maketitle

\begin{abstract}
We determine the feasible pairs of flattening rank exponents for decomposing a graph tensor across two prescribed cuts. After subtracting the weights crossing just one cut, the nontrivial boundary is a circular arc. On the four-cycle with edge weights $1,2,1,2$, fix the budgets on $12|34$ and $14|23$ at $1$ and $3/2$, respectively. Using all three cuts, we attain exponent $\sqrt{3}+\sqrt{63}/2$ on $13|24$. With those budgets fixed, every decomposition using at most two of these three cuts requires an exponent of at least $2+\sqrt{55}/2$ on $13|24$. The saving in the third exponent is at most twice that of the best pair, and a family of four-cycles approaches this factor. These results hold for exact computation over every field and at fixed relative Frobenius error over $\mathbb R$ and $\mathbb C$. For an explicit family of quartics, allowing a third middle cut reduces the optimal width exponent of set-multilinear algebraic branching programs from $7.8$ to $7.7$. We also determine the leading vertex count at arbitrary depth. The spectral lower bounds use Euclidean tensor geometry and, for approximation, the shared-label correlation theorem of arithmetic tensor geometry.
\end{abstract}

\section{Introduction}\label{sec:intro}
A sum of products can use different bipartitions of the variables in different terms. Restricted partition rank counts the products. We track how many use each cut and ask
\begin{quote}
\itshape How much can a third cut improve upon the best two-cut decomposition, and does this advantage persist under approximation?
\end{quote}
For a family $\cJ$ of bipartitions, write $R_J$ for matrix rank across $J$ and consider
\begin{equation}\label{decomp}
           X=\sum_{J\in\cJ}X_J,\qquad R_J(X_J)\le r_J .
\end{equation}
The usual objective minimizes $\sum_J r_J$. We prescribe $r_J\le d^{a_J+o(1)}$ and allow arbitrary cancellation between components.

\paragraph{The two-cut boundary.}
A graph tensor has an independent equality constraint of alphabet size $d^{w_e+o(1)}$ on each edge $e$. Indices at the same vertex are grouped. For cuts $J,K$ label each vertex by its two side bits. Let $u,v$ be the total weights crossing only $J$, only $K$, respectively, and $t,z$ the weights between cells $00,11$ and $01,10$, respectively. Put $P=t+z$ and $x_+=\max(0,x)$. By Theorems~\ref{main2} and~\ref{fixed}, budgets $a,b$ are feasible exactly when
\begin{equation}\label{circle}
 a\ge u+P\quad\text{or}\quad b\ge v+P\quad\text{or}\quad
 \big[tz>0\ \text{ and }\ (a-u)_+^2+(b-v)_+^2\ge 2(t^2+z^2)\big].
\end{equation}
The direct (single-cut) rank exponents are $u+P$ and $v+P$. The third alternative gives the entire trade-off below both. For $u=v=0$ and $t=z=1$, the least common exponent is $\sqrt 2$, the answer to Naslund's crossing problem \cite[Problem~12]{Naslund} given by \cite[Theorem~4.1 and Corollary~6.2]{EG}.

\paragraph{The advantage of three cuts.}
Number a four-cycle so that edge $i$ joins $i-1$ to $i$ cyclically. Denote the budgets on
\[
          A=12|34,\qquad B=14|23,\qquad D=13|24
\]
by $a,b,c$. Fix $a,b$ below their respective direct exponents. Within each model, let $C_j$ be the least $c$ using at most $j$ of these three cuts under the fixed budgets $a,b$. For weights $(1,2,1,2)$ and $(a,b)=(1,3/2)$ we prove
\[
        C_3\le\sqrt3+\sqrt{63}/2
              < 2+\sqrt{55}/2=C_2 .
\]
Every cut is necessary at the displayed upper bound. More generally, let $W$ be the exponent on $D$ alone. Then
\begin{equation}\label{firstfactor}
              W-C_2\ \le\ W-C_3\ \le\ 2(W-C_2).
\end{equation}
The constant two is optimal. We give examples with matching upper and lower bounds up to $o(1)$ in the exponent when one pair of opposite edges grows faster than the other.

\paragraph{An application to branching programs.}
An ordered set-multilinear algebraic branching program (ABP) reads four variable groups in a fixed order. Its middle cut separates the first two from the last two. Consider the quartic whose coefficient tensor is the graph tensor of the cycle with weights $(1,29/10,3,29/10)$ and diagonal $13$ of weight $19/5$, with $n_e=\lfloor d^{w_e}\rfloor$. For a sum of ordered programs we add their maximum layer widths. At fixed relative Frobenius error $0\le\eps<1$ on the coefficient tensor, allowing three orders instead of two reduces the least total width from
\[
                        d^{7.8+o(1)}\quad\text{to}\quad
                           (1-\eps^2+o(1))d^{7.7}.
\]
The first exponent holds even with shared vertices in a set-multilinear ABP using at most two middle cuts. The latter leading term is optimal with no restriction on the number of orders. At arbitrary depth, matching only the set-multilinear coefficients takes half as many vertices to leading order as computing the entire quartic exactly. The polar rank of the quadratic part governs the intermediate cases. We count vertices and allow dense edge labels.

\paragraph{Approximation.}
The two-cut boundary, the sharp factor in \eqref{firstfactor} and the ABP separation hold over every field for exact computation ($\eps=0$), and over $\R$ or $\C$ for every fixed relative Frobenius error $0<\eps<1$. The challenge is to control the correlation of the \emph{sum} in \eqref{decomp}. Whenever the three-cut budgets exclude every pair on the cycle, each component of a successful approximation has norm polynomially larger than the target norm. At fixed positive error, independent nonuniform labels reduce to uniform labels with edge weights given by the original Shannon entropies. Deterministic labels may be deleted.

\begin{table}[t]
\caption{Main results. Error denotes fixed relative Frobenius error over $\R$ or $\C$.}\label{tab:results}
\vspace{5pt}
\centering\small
\setlength{\tabcolsep}{3.4pt}
\renewcommand{\arraystretch}{1.10}
\begin{tabular}{@{}>{\raggedright\arraybackslash}p{.185\linewidth}>{\raggedright\arraybackslash}p{.392\linewidth}>{\raggedright\arraybackslash}p{.159\linewidth}>{\raggedright\arraybackslash}p{.19\linewidth}@{}}
\toprule
Model & Conclusion and scope & Statements & Main input\\
\midrule
Two cuts & Region \eqref{circle}, exact and with error & \ref{main2}, \ref{fixed} & ETG / ATG\\[3pt]
Four-cycle & Separation by two crossings and sharp factor two, including varying weights & \ref{necessary}--\ref{moving}, \ref{fixed}, \ref{scalederror} & ETG / ATG\\[3pt]
ABPs, two cuts & Width exponent $7.8$ in the example, $q+2$~for the family in~\eqref{graphparameters} & \ref{twoabp}, \ref{abperror} & ETG / ATG\\[3pt]
ABPs, all cuts & Sharp leading terms for width and vertices, including error & \ref{sharpabp}, \ref{polar} & Matrix rank and crossing\\[3pt]
Relaxation & Exact characterization by all spectral points & \ref{spectral} & Strict comparison\\[3pt]
Relaxation & Euclidean test, sharp on the cycle & \ref{forest}, \ref{relaxedcycle}, \ref{relaxerror} & Comparison and ETG / ATG\\[3pt]
Interpolation & Universal recovery on full scalar spaces over $\C$ & \ref{interp}, \ref{affine} & Algebraic\\[3pt]
Approximation & Norm bounds, compression, separation from the relaxation, symmetric traceless matrices and entropy substitution & \ref{deletion}--\ref{tracefree}, \ref{nonuniform} & Elementary\\[3pt]
Shared labels & Correlation decay from a common~price~gap & \ref{upgrade}, \ref{finitecor} & ATG\\[3pt]
Cancellation & Norm growth when all pairs fail & \ref{instability} & ATG and rank\\
\bottomrule
\end{tabular}
\par\smallskip
\parbox{\linewidth}{\footnotesize ETG / ATG denotes Euclidean tensor geometry \cite{EG} for exact lower bounds and the shared-label correlation theorem of arithmetic tensor geometry \cite{ATG} for approximation. Theorem~\ref{spectral} uses only strict comparison, a form of Strassen duality (\cite{Strassen}, \cite[Lemma~2.2]{EG}). Appendix~\ref{app:cross} proves the integral crossing construction.}
\end{table}

\subsection{Technical overview}
Place the ends of each edge at opposite unit vectors. A component costs less than the target if the norm of the weighted sum across its cut exceeds its rank exponent. We seek one placement for all cuts. For the two common edge bundles of weights $t,z$, let $U,V$ be their weighted sums on side $0$ of $J$. They contribute $U+V$ on $J$ and $U-V$ on $K$. The parallelogram identity gives \eqref{circle}. Quantifying the price gap lets us treat vanishing deficits.

Multiplying low-rank terms on different cuts can destroy both rank bounds. Instead, expand a crossing polynomial first at zero and then at one. Each coefficient left after the first cut has two simultaneous rank bounds. One determines the remaining budget on $B$ for the second crossing. The other controls its cost on $D$.

For ABPs a diagonal edge raises both adjacent costs equally without changing the cost on $D$. A flattening that splits two vertices bounds the first and last layers.

For the equal-weight four-cycle ($w_i=1$) with $a=b=1$, the product relaxation attains the directional lower bound $2\sqrt3$. The tensor upper bound $2+\sqrt3$ is also the threshold for linear recovery on each full scalar space in Section~\ref{sec:interp}. Identities specific to the crossing coefficients need not hold on these spaces. The optimum for arbitrary sums lies between the two bounds.

\paragraph{Prior work.}
Naslund \cite[Problem~13]{Naslund} asked for the restricted partition rank of products of diagonal tensors. Karam \cite[Theorem~1.4]{Karam} obtained a power lower bound when every allowed partition splits a block. Peng \cite[Theorems~1, 3 and Lemma~A.1]{Peng} gave linear lower bounds, characterized superlinear power growth for at most five partitions, and used a common set of directions for all cuts. Denker et al.\ \cite{Denker} studied maximum overlap for prescribed numbers of terms on different bipartitions. Here the alphabet sizes and the cut budgets vary independently. We determine the asymmetric two-cut region and compare its pairwise predictions with three-cut decompositions.

\paragraph{Organization.}
Table~\ref{tab:results} summarizes the main results. Part I treats two cuts (Section~\ref{sec:price}), three cuts (Section~\ref{sec:cycle}), ABPs (Section~\ref{sec:abp}) and the limits of the methods (Section~\ref{sec:limits}). Part II develops elementary approximation bounds (Section~\ref{sec:elem}), converts price gaps into correlation bounds (Section~\ref{sec:upgrade}) and studies cancellation, nonuniform labels and the remaining four-cycle problem (Section~\ref{sec:stability}).

\clearpage
\part{Exact Trade-offs and Separations}\label{part:exact}
\section{Graph tensors and two cuts}\label{sec:price}
\subsection{Tensors, cuts and exponents}
Let $G=(V,E)$ be a fixed finite loopless multigraph. Write $[n]=\{1,\ldots,n\}$. For $e=ij$ give each endpoint a separate factor $\F^{n_e}$ with standard basis $(e_s)$. Let
\[
 E_{ij}(n)=\sum_{s=1}^{n}e_s\otimes e_s,\qquad
 T_G(\mathbf n)=\bigotimes_{e=ij}E_{ij}(n_e).
\]
We group the factors incident to each vertex. The symbol $\bo$ denotes a tensor product with corresponding factors grouped. Across $J|J^c$, put $N_J=\prod_{e\in\partial J} n_e$. By expanding the crossing edges, $T_G$ has rank $N_J$ on this cut, with all nonzero singular values equal over $\R$ and $\C$. Indeed the internal edges contribute fixed vectors, and distinct crossing assignments give orthogonal vectors on each side. We identify a cut with either of its sides.

Fix a field $\F$, edge sizes $n_e=d^{w_e+o(1)}$ and a nonempty family of cuts. Weights and budgets are nonnegative. In Part I, unless an error tolerance is specified, feasibility means that $T_G=X$ in \eqref{decomp} with $r_J\le d^{a_J+o(1)}$ for every sufficiently large integer $d$. A cut $J$ is \emph{closed} if we require $X_J=0$ and \emph{open} otherwise. An open cut with budget zero still allows $d^{o(1)}$ products. We call $w(J)=\sum_{e\in\partial J}w_e$ the direct exponent on $J$. An integral rank bound means a factorization into that many outer products of integer vectors. Such bounds specialize to every field and to every commutative ring.

All exponent regions considered here are upward closed and closed under limits of feasible vectors. For the latter assertion, choose increasing size thresholds beyond which the $j$th construction in a convergent sequence has overhead at most $1/j$ in every exponent. Use it until the next threshold. This applies equally at a fixed error tolerance. All logarithms are natural unless a base is displayed.

\subsection{Euclidean prices}
A spectral point on a fixed set of parties is a nonnegative function $F$ on tensors, normalized by $F(0)=0,F(1)=1$, additive under direct sums, multiplicative under $\bo$, and nonincreasing under separate linear maps at the parties \cite{Strassen}. Adjoin one-dimensional factors at unused parties. For a finite nonempty set $S$ in a Euclidean space, let
\[
  \Delta(S)=\sqrt{2\pi}\,\E\max_{x\in S}\ip{g}{x},
\]
where $g$ is standard Gaussian. This is the length of a segment and is at most $\pi$ for any subset of the planar unit disk, by $\E\norm g=\sqrt{\pi/2}$ in dimension two.

By \cite[Theorems~1.1 and~5.3]{EG}, for every finite $k\ge1$ and every field there are compatible ordinary spectral price systems on $\R^k$. Here \emph{ordinary} means that prices come from Strassen spectral points. Place indices at points and group those at the same point. On each finite set $S$ of positive diameter the price is $H=\Delta(S)\log F_S$ for a spectral point $F_S$. Adding unused points does not change prices. A shared label of size $n$ on $P\subseteq S$ costs $\Delta(P)\log n$, in particular $\norm{x-y}\log n$ for a label between $x,y$. We put $H(0)=-\infty$. Prices add on tensor products. The sum on common output sites is a local image of the direct sum, so
\begin{equation}\label{sum}
 H\left(\sum_{i=1}^m X_i\right)\le
 \Delta(S)\log\sum_{i=1}^m\exp\big(H(X_i)/\Delta(S)\big)
 \le\max_i H(X_i)+\Delta(S)\log m .
\end{equation}
These properties hold for every ordinary system on all of $\R^k$ with Euclidean distances for binary labels. In particular the scale on finite subsets is fixed by \cite[Theorem~5.3]{EG}.\footnote{The Lean scope statement \cite{LeanScope} reports the construction of finite-dimensional Euclidean prices over every field and the mean-width formula on finite-dimensional convex Euclidean charts in a CAT(0) space with jointly convex diagonal prices. The infinite-dimensional Hilbert space extension is outside that formalization and is not needed here.}

A rank-$r_J$ component can be produced at two auxiliary points, one per side of $J$, joined by a label of size $r_J$. At each point use the local array of factors of the rank decomposition. Move each output index to its assigned point by contracting with a label of its own size. This gives an upper bound on $H(X_J)$ by the total price of the labels used. The auxiliary points can vary with $J$. They carry trivial factors after the contractions, so they are removed before \eqref{sum} is applied.

\subsection{One placement for all cuts}\label{sec:direction}
The target distinguishes the two ends of an edge even if its two indices belong to much larger vertex spaces. We use that freedom to assign a separate unit direction to every edge. Place the endpoint at $i$ of $e=ij$ at $u_{ie}=-u_{je}$, and denote the set of output positions by $S$. For a vector of weights $v$ define
\[
 f_v(J)=\sum_{i\in J}\sum_{e\ni i}v_e u_{ie}.
\]
The norm is the same for either side of $J$. Use actual values
$\wtw_e=\log_d n_e$, $\wtW=\sum_e\wtw_e>0$ and $\wta_J=\log_d r_J$ for positive ranks. The target has price $2\wtW\log d$.

\begin{lemma}[Price gap for a cut]\label{directions}
At this placement, a cut with $\delta_J=\norm{f_{\wtw}(J)}-\wta_J>0$ has a two-point construction of cost at most
\begin{equation}\label{cutgap}
                  H(T_G)-\frac{\delta_J^2}{\wtW}\log d .
\end{equation}
The points and bound work for every ordinary Euclidean system on the ambient space. One may always attain cost at most $H(T_G)$ by placing both points at the origin. Thus if the $m$ nonzero components of an exact sum have $\delta=\min_J\delta_J>0$, then
\begin{equation}\label{exactgap}
                 \frac{\delta^2}{\wtW}\log d\le\Delta(S)\log m .
\end{equation}
\end{lemma}
\begin{proof}
Take $z=f_{\wtw}(J)/\norm{f_{\wtw}(J)}$ and use $tz,-tz$ for the two sides. For unit vectors $\norm{u-tz}\le1-t\ip{u}{z}+t^2/2$. Since the sum on the other side is $-f_{\wtw}(J)$, the cost divided by $\log d$ is at most
\[
       2\wtW-2t\norm{f_{\wtw}(J)}+\wtW t^2+2t\wta_J.
\]
Use $t=\delta_J/\wtW$ and then \eqref{sum}.
\end{proof}

For limiting weights, a necessary condition for exact feasibility is therefore
\begin{equation}\label{direction}
  \text{for every choice of directions, some open } J
            \text{ satisfies }\quad a_J\ge\norm{f_w(J)}.
\end{equation}
Indeed a strict violation has a common positive margin for all large $d$, since there are finitely many cuts. This quantifier order will matter also for approximation.

\paragraph{Internal networks.}
The same calculation works if a component uses auxiliary vertices $h$, internal edge dimensions $d^{b_{hk}}$, and a separate output index $(i,e)$ emitted from $h(i,e)$. Put
\[
 g=\max_{\norm{z_h}\le1}
  \left(\sum_{i,e\ni i}\wtw_e\ip{u_{ie}}{z_{h(i,e)}}
       -\sum_{hk} b_{hk}\norm{z_h-z_k}\right).
\]
Placing each $h$ at $tz_h$ gives cost at most $(2\wtW-tg+\wtW t^2)\log d$. Thus the gap is at least $g^2\log d/(4\wtW)$. For a tree $g=0$ precisely when each edge capacity bounds the norm of the sum of weighted endpoint vectors on either side. Necessity follows by choosing opposite constant vectors on the two subtrees. For sufficiency root the tree and telescope the first sum over parent-child differences, using that the total endpoint vector is zero. Each difference is paired with its subtree sum, so Cauchy--Schwarz gives the bound.

\subsection{The two-cut theorem}
For two cuts $J,K$ let $u,v$ be the respective weights of the singly crossing edges. Write $t,z$ for the weights between opposite cells $00$--$11$ and $01$--$10$. The first bundle contributes with the same sign to both cuts, the second with opposite signs. Put $P=t+z$ and $P_0=|t-z|$.

\begin{theorem}[Two cuts]\label{main2}
Either direct budget $a\ge u+P$ or $b\ge v+P$ suffices. Below both direct budgets an exact decomposition exists over a given field if and only if
\[
           P_0<a-u<P,\qquad
           b-v\ge\sqrt{P^2+P_0^2-(a-u)^2}.
\]
Equivalently the region is \eqref{circle}. Every feasible point admits integral factorizations. At every excluded point a single planar placement violates \eqref{direction} with a positive margin.
\end{theorem}

The algebraic input is a version of the shifted crossing identity \cite[Theorem~4.1]{EG}. The fermionic construction goes back to \cite[Appendix~B]{Anthropic} and its integral form to Khoruzhii \cite{Khoruzhii}. Pokutta \cite{Pokutta} uses exact energy levels and balanced compositions. Sra \cite{Sra} treats common exponents for partial-transpose rank. We need simultaneous estimates on two expansions of one polynomial. In Appendix~\ref{app:cross} we combine the shift with the collision expansion of \cite[Proposition~13.1]{Fusion} and prove the required integral bounds.

For four indices $I,J,\alpha,\beta$ let the flattenings $0,1,\infty$ be
\[
       I\alpha|J\beta,\qquad IJ|\alpha\beta,\qquad I\beta|J\alpha.
\]

\begin{lemma}[Integral crossing polynomial]\label{poly}
Let the pairs $(I,J)$ and $(\alpha,\beta)$ have sizes $d^{t+o(1)}$ and $d^{z+o(1)}$, where $t,z>0$ are fixed. Put
\[
 c_* =2\left(\int_0^\infty\log(1+e^{-s})\,ds\right)^{1/2},
       \qquad M=(\log d/c_*)^2 .
\]
There is an integer tensor polynomial
$F(x)=\sum_i F_i x^i=\sum_i G_i(x-1)^i$
of degree at most $L_*=(2t^2+2z^2+o(1))M$, with $F(1)_{IJ\alpha\beta}=\delta_{IJ}\delta_{\alpha\beta}$, such that uniformly for $0\le i\le L_*$,
\begin{align}
     R_0(F_i),\ R_1(G_i)&\le d^{\sqrt{i/M}+o(1)},\label{rankzero}\\
     R_\infty(F_i),\ R_\infty(G_i)&\le d^{\sqrt{(L_*-i)/M}+o(1)}.\label{rankinf}
\end{align}
All four bounds admit integral factorizations.
\end{lemma}

For $0\le x\le t+z$ split $F(1)=\sum_i F_i$ at $\lfloor x^2 M\rfloor$. The two pieces have exponents at most $x,\sqrt{2t^2+2z^2-x^2}$ on the two transverse cuts, since the number of coefficients is polynomial in $\log d$. Section~\ref{sec:cycle} will use the estimates on $G_i$ as well.

\begin{proof}[Proof of Theorem~\ref{main2}]
Orient both common bundles from the chosen side of $J$. Use a common direction within each bundle, giving vectors $U,V$ of lengths $t,z$. The contributions on $J,K$ are $U+V,U-V$. Orient singly crossing edges along the corresponding resultant, choosing arbitrary directions if it is zero. The two norms in \eqref{direction} are
\[
       u+x,\quad v+y,\qquad
       x=\norm{U+V},\quad y=\norm{U-V},\quad
       x^2+y^2=P^2+P_0^2.
\]
For $tz>0$, $x$ runs through $[P_0,P]$ in a plane. If $a<u+P$ and $b<v+P$, take $x>a-u$ tending to $\max(P_0,a-u)$. Then \eqref{direction} forces
\[
          b\ge v+\sqrt{P^2+P_0^2-\max(P_0,a-u)^2}.
\]
In this range this is equivalent to the last alternative of \eqref{circle}. If $tz=0$, both direct exponents occur simultaneously, also when $P=0$. In every excluded case the direction choice can thus be made with both inequalities strict.

For sufficiency expand on a single cut if one of the first two bounds holds. Otherwise $P_0<a-u<P$ and both common weights are positive. Merge all labels between each pair of opposite cells into one alphabet. Each cell lies wholly on one side of each cut, so these identifications and their inverses preserve both ranks. Apply Lemma~\ref{poly} with $x=a-u$ to the common bundles and multiply both summands by the other edges. This adds $u$ and $v$ to the respective exponents. The construction works for every sequence of integer dimensions with these exponents.
\end{proof}

In particular the minimal budget vectors are the undominated direct endpoints $(u+P,0),(0,v+P)$ and the open arc
$(u+x,v+\sqrt{P^2+P_0^2-x^2})$ for $P_0<x<P$. There is no arc when $tz=0$. If a cut is closed the other must attain its direct exponent.

\section{Three cuts on a four-cycle}\label{sec:cycle}
Let $T$ be the coefficient tensor of $\tr(M_1M_2M_3M_4)$, where $M_i$ is $n_i$ by $n_{i+1}$ and subscripts are cyclic. Its edge $i$ joins $i-1$ to $i$. Assume $w_i>0$ and put
\[
 \begin{array}{lll}
  p=w_1+w_3,&p_0=|w_1-w_3|,&L_p=p-p_0,\\
  q=w_2+w_4,&q_0=|w_2-w_4|,&L_q=q-q_0 .
 \end{array}
\]
The direct exponents of $A,B,D$ are $p,q,W=p+q$, respectively. Write
\[
 h_p(x)=\min\{p,\sqrt{(p^2+p_0^2-x^2)_+}\}\quad (x\ge0)
\]
and define $h_q$ similarly. The subscripts $p,q$ refer to the two edge pairs even when their totals coincide. Throughout this section $0\le a<p$, $0\le b<q$. Otherwise one adjacent cut suffices. Let $C_2(a,b)$ and $C_3(a,b)$ be the least third exponents with at most two cuts and with all three cuts, respectively, for exact computation.
The field is implicit in $C_3$. We use $C_j^\eps$ for the corresponding fixed-error quantities in Part II.

\subsection{The best pair and the directional bound}
\begin{proposition}\label{necessary}
For exact decompositions,
\begin{align}
 C_2(a,b)&=\min\{q+h_p(a),p+h_q(b)\},\label{pair}\\
 C_3(a,b)&\ge h_p(a)+h_q(b).\label{vector}
\end{align}
Equality holds in \eqref{vector} if $a\le p_0$ or $b\le q_0$. Below the right side of \eqref{vector} there is a strict planar violation of \eqref{direction}. The same holds below each individual two-cut threshold when only that pair is allowed.
\end{proposition}
\begin{proof}
No edge crosses both $A$ and $B$, so $D$ cannot be closed. For $A,D$ the common edges are $1,3$, and the weight crossing only $D$ is $q$. The other pair is symmetric. Theorem~\ref{main2} gives \eqref{pair}.

Let $X_1,X_3,Y_2,Y_4$ be the weighted endpoint directions at odd vertices. The three norms in \eqref{direction} are
\[
 \norm{X_1-X_3},\qquad\norm{Y_2-Y_4},\qquad
 \norm{X_1+X_3+Y_2+Y_4}.
\]
Take the first two norms down to $\max(a,p_0),\max(b,q_0)$ from strictly above the budgets, keeping the two sums parallel and codirected. The parallelogram identity gives \eqref{vector}. The triangle inequality shows that no choice of directions improves it. On the stated plateaus \eqref{pair} matches this bound. Taking the directions sufficiently close to their limits gives the strict violations.
\end{proof}

\paragraph{A margin used below.}
At $w_i=1$, $(a,b,c)=(1,1,3.6)$, the same calculation for $A,D$ or $B,D$ permits adjacent norm $1.08$ and $D$ norm $2+\sqrt{4-1.08^2}>3.68$. For $A,B$ both norms can be $2$. Thus each pair has a planar violation with margin at least $0.08$.

\subsection{Crossing one pair and then the other}
Split the equality tensor on edges $1,3$ into components on $A$ and $D$. Edges $2,4$ do not cross $A$, so multiplying the $A$ component by their equality tensors preserves its $A$ rank. To use $B$ as well, we must control the $B$ rank of the $D$ component. Lemma~\ref{poly} lets us do this one coefficient at a time.

For $0\le u\le L_p$ define
\[
 g_p(u)=p-\sqrt{p^2-2p_0u-u^2}.
\]
It is strictly increasing and strictly convex, with $g_p(0)=0$, $g_p(L_p)=L_p$. In particular $g_p(u)<u$ in the interior. Use the analogous notation for $g_q$ on $[0,L_q]$. Put
\[
 u=(a-p_0)_+,\qquad v=(b-q_0)_+,\qquad d_p=\min(a,L_p),\qquad d_q=\min(b,L_q).
\]
The individual savings in the exponent of $D$ are $S_p=g_p(u)=p-h_p(a)$ and $S_q=g_q(v)=q-h_q(b)$.

\begin{theorem}[Two successive crossings]\label{construct}
The two orders of successive crossings yield integral factorizations with third exponents bounded above by $U_{pq}$ and $U_{qp}$, defined by \eqref{envelope} and its reversal. The smaller of these bounds satisfies
\begin{align}
 C_3(a,b)&\le C_{\con}:=\min\{U_{pq},U_{qp}\}
            =W-\max\{S_p,S_q,J_{pq},J_{qp}\},\label{closed}\\
 J_{pq}&=S_p+g_q((v-d_p)_+),\qquad
 J_{qp}=S_q+g_p((u-d_q)_+).\nonumber
\end{align}
The inequality $C_{\con}<C_2(a,b)$ holds if and only if
\begin{equation}\label{strict}
                v>d_p,\qquad g_p(u)>g_q(v)-g_q(v-d_p)
\end{equation}
or the analogous conditions with the two pairs interchanged. The two possibilities are mutually exclusive.
\end{theorem}
\begin{proof}
First use Lemma~\ref{poly} on edges $1,3$, with $0,1,\infty$ corresponding to $A,B,D$. Indeed $B$ keeps these two edges intact and the other cuts are transverse. Assign the coefficients $F_i$ for $i\le\lfloor a^2 M\rfloor$, multiplied by the entire second pair, to $A$. For higher indices change the expansion point using
\[
        F_i=\sum_{j\ge i}(-1)^{j-i}\binom ji G_j .
\]
For $x=\sqrt{j/M}$, the $B,D$ exponents of $G_j$ are at most $\min(x,L_p)+o(1)$ and $h_p(x)+o(1)$. The dimensional bounds used here are $\min(n_1^2,n_3^2)$ on $B$ and $n_1n_3$ on $D$. They are integral bounds, by factoring through an identity matrix.

If $\min(x,L_p)\ge b$, assign the product with the second pair to $D$. Otherwise decompose edges $2,4$ across $B,D$ with $B$ exponent $b-\min(x,L_p)$. A budget below $q_0$ can be left unused. Ranks multiply on the same cut. The uniform estimates and the polynomial number of coefficients in $\log d$ give the following upper bound on the third exponent for the order $p,q$
\begin{equation}\label{envelope}
 U_{pq}=\max_{a\le x\le\sqrt{p^2+p_0^2}}
  \left\{h_p(x)+h_q\big((b-\min(x,L_p))_+\big)\right\}.
\end{equation}
Rounding and the $o(1)$ perturbation of the upper limit are harmless by continuity. Exchanging $(p,p_0,a)$ and $(q,q_0,b)$ gives $U_{qp}$. We now minimize these two numerical bounds.

Write $S=W-U_{pq}$. By monotonicity $S\ge S_p$, and evaluation at $x=a$ gives $S\le J_{pq}$. By strict increase of $g_q$, $J_{pq}>S_p$ is equivalent to $v>d_p$. In that case $J_{pq}>S_q$ is precisely the second inequality of \eqref{strict}. Assume both inequalities, so $u>0$. For $a\ge L_p$ the second term in \eqref{envelope} is constant. For $a<L_p$ minimize the savings on $[a,L_p]$, namely
\[
                 g_p(x-p_0)+g_q((v-x)_+).
\]
The positive part preserves convexity here because $g_q$ is increasing and convex. Its right derivative at $a$ is positive since
\[
 g_p'(u)\ \ge\ \frac{g_p(u)}{u}\
 >\ \frac{g_q(v)-g_q(v-a)}{u}\
 \ge\ \frac au g_q'(v-a)\ \ge\ g_q'(v-a).
\]
For $x>L_p$ the second term is constant and the first saving is nondecreasing. Thus $W-U_{pq}=J_{pq}$ whenever $J_{pq}>\max(S_p,S_q)$. The same conclusion holds in the opposite order with the subscripts exchanged. Since $d_p\ge u$ and $d_q\ge v$, the two strict alternatives cannot both hold. If neither holds, the savings of the two orders lie between their respective individual savings and $\max(S_p,S_q)$. Taking the larger saving proves \eqref{closed} and \eqref{strict}.
\end{proof}

\begin{theorem}[Three cuts are necessary]\label{main3}
For weights $(1,2,1,2)$ and budgets $a=1,b=3/2$, the exact integral construction achieves $c=\sqrt3+\sqrt{63}/2$. Closing $A$ requires $c\ge 2+\sqrt{55}/2$, closing $B$ requires $c\ge 4+\sqrt3$, and closing $D$ is impossible. These are sharp two-cut thresholds.
\end{theorem}
\begin{proof}
Here $p=2,q=4,p_0=q_0=0$. In \eqref{envelope} the maximum is at $x=1$, since $x/2>(3/2-x)/4$ on $[1,3/2]$ and the second term is constant thereafter. This gives $\sqrt3+\sqrt{63}/2$. The two thresholds in \eqref{pair} are $4+\sqrt3$ and $2+\sqrt{55}/2$. The constructed value is less than $5.70068$, and both thresholds exceed $5.70809$, as follows by squaring.
\end{proof}

\subsection{When does the bound improve on the best pair?}
\begin{theorem}\label{maxgain}
The supremum of $C_2-C_{\con}$ over $a<p,b<q$ is zero for $L_p=L_q$. For $L_p<L_q$ it is
\begin{equation}\label{maxdiff}
         g_q\big(\sqrt{q_0^2+2qL_p-L_p^2}-q_0-L_p\big)>0 .
\end{equation}
Only $U_{pq}$ can be strictly smaller than $C_2$ in this case. For $L_q<L_p$ interchange the pairs.
\end{theorem}
\begin{proof}
Suppose $L_p\ge L_q$ and \eqref{strict} holds. Then $a=d_p<L_q$ and $u>0$. For $0<x<L_q$,
\[
 p-\sqrt{p^2+p_0^2-x^2}\le L_p-\sqrt{L_p^2-x^2}
       \le L_q-\sqrt{L_q^2-x^2}\le g_q(x).
\]
The outer inequalities follow by squaring after substituting $p=L_p+p_0$, $q=L_q+q_0$. The middle one follows because $s-\sqrt{s^2-x^2}$ decreases in $s$. With $x=a$ this contradicts $g_q(v)-g_q(v-a)\ge g_q(a)$.

Now $L_p<L_q$. Fix $a$ and put $r=g_p(u)$, $y(r)=g_q^{-1}(r)=\sqrt{q_0^2+2qr-r^2}-q_0$. The positive part of the gain from $J_{pq}$ is
\[
           [g_q((v-d_p)_+)-(g_q(v)-r)_+]_+ .
\]
This increases weakly up to $v=y(r)$ and decreases weakly thereafter by convexity. Its maximum is $g_q((y(r)-d_p)_+)$. For $r>0$ the identity $a^2=p_0^2+2pr-r^2$ gives $d_p\ge\sqrt{2L_p r-r^2}$, which also holds for $r=0$. It suffices to maximize
$y(r)-\sqrt{2L_p r-r^2}$ on $[0,L_p]$. With $R=\sqrt{q^2+q_0^2}$ its derivative has the sign of
\[
                       (q-r)/R-(L_p-r)/L_p
\]
by monotonicity of $z/\sqrt{1-z^2}$. This affine function is increasing. The maximum is thus at an endpoint. The values are $0$ and $y(L_p)-L_p>0$, using $g_q(L_p)<L_p$. Take $a\uparrow p$ and $v=y(r)$ to approach the latter value.
\end{proof}
For the weights in Theorem~\ref{main3}, the supremum is $4-\sqrt{16-(\sqrt{12}-2)^2}$, approximately $0.278$. Theorem~\ref{maxgain} optimizes the bounds in \eqref{envelope}. Additional cancellations could lower the ranks of the constructed tensors. When $L_p=L_q$, the identity $C_{\con}=C_2$ leaves open whether $C_3<C_2$ is possible.

\subsection{Sharpness of the factor two bound}\label{sec:scales}
Write $S_j=W-C_j$ for $j=2,3$. By \eqref{pair} and \eqref{vector},
\begin{equation}\label{factor}
       S_3\le S_p+S_q\le 2S_2,\qquad S_3-S_2\le\min\{S_p,S_q\}.
\end{equation}
Both bounds are sharp in the following sense.

\begin{theorem}[Savings on two scales]\label{scale}
Fix $p,p_0$, $p_0<a<p$, and $r>0$. Let $s=p-h_p(a)$ and $m=\min(a,L_p)$. Take $w_2=w_4=q/2$ and $b=\sqrt{2qr-r^2}$ for $q>r$. For all sufficiently large fixed $q$,
\begin{align}
 q+h_p(a)-r\le C_3(a,b)
 &\le h_p(a)+\sqrt{q^2-(b-m)^2}\label{sep}\\
 &=q+h_p(a)-r+m\sqrt{2r/q}+O(q^{-1}).\nonumber
\end{align}
Thus $S_3-S_2\to\min(s,r)$ as $q\to\infty$, and $S_3/S_2\to2$ for $r=s$.

There is also a simultaneous limit. Put $T_0=\log d$, $q=T_0^\eta$, $0<\eta<1/2$, and $n_i=\lfloor d^{w_i}\rfloor$. Impose the actual caps $\lfloor d^a\rfloor,\lfloor d^b\rfloor$. Let $M_j$ be the least number of $D$ terms with at most $j$ open cuts. For exact computation over any field,
\begin{align}
 \log_d M_3&=p+q-s-r+O(q^{-1/2}),\label{vary}\\
 \log_d M_2&=p+q-\max(s,r)+O(\sqrt{q/T_0}).\nonumber
\end{align}
In particular $M_2/M_3=d^{\min(s,r)+o(1)}$.
\end{theorem}

For fixed weights, the sharp factor follows by letting $d$ tend to infinity first and then letting $q$ grow. The simultaneous limit requires a finite estimate. The following lemma records the entire price calculation for that limit, including the dependence on its free constant $K$.

\begin{lemma}[Varying weights]\label{moving}
In the simultaneous regime of Theorem~\ref{scale} set
\[
        B_3=p+q-s-r,\qquad B_2=p+q-\max(s,r).
\]
There is a constant $C_0$ independent of $d$ and $K$ with the following property. Fix $K>0$ and put $\xi=K\sqrt{q/T_0}$. For all sufficiently large $d$ (depending on $K$), if the first two caps hold and a sum using at most $j$ cuts, $j=2,3$, has $r_D\le d^{B_j-C_0\xi}$, there is a planar placement at which every nonzero component satisfies
\begin{equation}\label{movinggap}
                H(X_J)\le H(T)-K^2 q/\wtW,\qquad \wtW=p+q+o(1).
\end{equation}
This bound holds for every ordinary system on that plane.
\end{lemma}
\begin{proof}
Use the directions of Proposition~\ref{necessary}, now at the actual weights $\wtw_i=\log_d n_i$. Denote the actual pair totals and imbalances by hats. The rounding errors are $O(e^{-c_0T_0}/T_0)$ for a fixed $c_0>0$, since each weight is bounded below. Choose the two difference norms $a+2\xi,b+2\xi$ and align the sums. These choices are interior for all large $d$ because $p_0<a<p$ and $b=\Theta(\sqrt q)$. The two resulting sum norms are
\begin{align*}
 \sqrt{\widehat p^2+\widehat p_0^2-(a+2\xi)^2}
   &= h_p(a)+O(\xi),\\
 \sqrt{\widehat q^2-(b+2\xi)^2}
   &= q-r+O\left(\frac{b\xi+\xi^2}{q}+|\widehat q-q|\right).
\end{align*}
For the first estimate $h_p(a)>0$ is fixed. For the second, subtract the squares and divide by a sum at least $q-r$. The implied constants can be chosen independent of $K$ once $\xi$ is small and rounding errors are below $\xi$.

With both adjacent cuts allowed, the $D$ norm is at least $B_3-O(\xi)$. When one adjacent cut is closed, choose the full sum norm $\widehat p$ or $\widehat q$ for that pair. The $D$ norm is then at least $B_2-O(\xi)$. If $D$ is closed, only the adjacent gaps are needed. In every case, choosing $C_0$ larger by one than the uniform error constant gives gaps at least $\xi$ on all used cuts. Equation~\eqref{cutgap} gives \eqref{movinggap}, since $\xi^2\log d=K^2q$.
\end{proof}

\begin{proof}[Proof of Theorem~\ref{scale}]
For fixed $q$, $h_q(b)=q-r$, so \eqref{vector} gives the lower bound. Also $v=b\to\infty$ and
\[
 g_q(b)-g_q(b-m)=\frac{2mb-m^2}{\sqrt{q^2-(b-m)^2}+q-r}
                     =m\sqrt{2r/q}+O(q^{-1}).
\]
Apply \eqref{strict} for large $q$ and then \eqref{closed}.

In the simultaneous limit choose $K^2>\pi\log3$. The gap \eqref{movinggap} eventually exceeds $\Delta(S)\log3$ because $q/\wtW\to1$ and $\Delta(S)\le\pi$. Equation~\eqref{sum} rules out the sum in Lemma~\ref{moving}. This gives both lower bounds with error $O(\sqrt{q/T_0})$.

For the upper bound we use the uniform two-cut estimate of Lemma~\ref{uniform} in Appendix~\ref{app:cross}. Cross the first pair with $A$ exponent parameter $a-K_1/\sqrt{T_0}$. Multiply its $A$ component by the second pair. Its other component has $D$ exponent at most $h_p(a)+O(T_0^{-1/2})$ and $B$ exponent at most $L_p$ by dimension. Cross the second pair with $B$ parameter $b-L_p-K_2\sqrt{q/T_0}$ and multiply by that other component. With sufficiently large fixed $K_1,K_2$ the two integer caps hold, and the third exponent is at most
\[
 h_p(a)+\sqrt{q^2-(b-L_p)^2}+O(\sqrt{q/T_0})
             = h_p(a)+q-r+O(q^{-1/2}).
\]
Here $\sqrt{q/T_0}=o(q^{-1/2})$. Crossing just one pair with parameters $a-K_1/\sqrt{T_0}$ or $b-K_2\sqrt{q/T_0}$ gives the asserted upper bound for $M_2$.
\end{proof}

Thus the error in the log rank to base $d$ is small compared with the extra saving $\min(s,r)$. For fixed weights, \eqref{sep} still leaves a gap.

\section{Algebraic branching programs}\label{sec:abp}
Bhargav, Dwivedi and Saxena \cite{BDS} relate sums of ordered programs at low degree to general ABPs. Chatterjee, Kush, Saraf and Shpilka \cite{CKSS} prove superpolynomial lower bounds for such sums at degrees $\omega(\log n)$ with $n$ variables per group. Here we fix degree four and compare two and three middle cuts of the same polynomial. The size measures below count vertices. A linear form on an edge is given as one label.
The middle layer turns a width bound into a sum of cut ranks. For three cuts, the reverse implication can lose width at the two outer layers. We choose the weights so that one of those layers determines the leading term.

\subsection{Quartics and their middle cuts}
For a graph on four vertices define
\[
     F_G=\sum_{(s_e)\in\prod_e[n_e]}\prod_{i=1}^4 X_{i,(s_e:e\ni i)}.
\]
Its coefficient tensor is $T_G$. A set-multilinear ABP is layered, with source and sink labeled by $\varnothing$ and $[4]$. Each vertex is labeled by the set of groups read so far. An edge adds one group and carries a homogeneous linear form in that group. The polynomial is the sum of products of edge labels over source-sink paths. An approximation is tested in relative Frobenius norm on the coefficient tensor, with $0\le\eps<1$ over $\R,\C$. For an arbitrary fixed field we take exact computation. Write $\lambda=1-\eps^2$, with $\lambda=1$ in the exact case. In an ordered program the group sequence is fixed.

At a middle vertex the sum of prefixes times the sum of suffixes gives its entire contribution. Thus $w$ middle vertices yield \eqref{decomp} with at most $w$ products in total, even with sharing. Conversely, for a rank-$r$ component on $ij|kl$, write its polynomial as
\[
                  \sum_{h=1}^r (X_i^\top U_h X_j)(X_k^\top V_h X_l).
\]
In order $i,j,k,l$, internal layer sizes $\dim X_i,r,\dim X_l$ suffice. Store the first variables, form the $r$ left factors, collect the coefficients of the last variables by linear combinations with labels from group $k$, and multiply by the last variables.

\subsection{A cycle with a diagonal}
We use a cycle of weights $(1,q/2,3,q/2)$ and an additional edge $13$ of weight $t$. Take $n_e=\lfloor d^{w_e}\rfloor$. Write $m_i=\dim X_i$. For $2<\alpha<4$ with $\alpha-2<q$, there is a decomposition of middle exponents at most
\begin{equation}\label{abpupper}
       t+\alpha,\quad t+\alpha,\quad
       \sqrt{20-\alpha^2}+\sqrt{q^2-(\alpha-2)^2}.
\end{equation}
Indeed cross edges $1,3$ into $U+V$ on $A,D$ at parameter $\alpha$. By dimension $R_B(V)\le d^2$. Cross edges $2,4$ into $U'+V'$ on $B,D$ at parameter $\alpha-2$. Take
\[
         U\bo(U'+V'),\qquad V\bo U',\qquad V\bo V'.
\]
Restoring edge $13$ increases only the first two exponents, each by $t$. Use the respective orders
\begin{equation}\label{orders}
                      2134,\qquad 4132,\qquad 1324 .
\end{equation}

For exact computation, Theorem~\ref{main2} gives these necessary conditions on a common middle exponent $z$, for $q\ge4$ and $z<4+t$.
\begin{equation}\label{abppairs}
 \begin{array}{cl}
 A,B & \text{impossible},\\
 A,D & z\ge q+h_4((z-t)_+),\\
 B,D & z\ge 4+h_q((z-t)_+).
 \end{array}
\end{equation}
Here $h_4$ uses imbalance $2$ and $h_q$ uses zero. Indeed the single edge $13$ is the entire common bundle for $A,B$ and crosses only the adjacent cut in the other two pairs.
In each excluded case Theorem~\ref{main2} supplies a strict directional violation for the two cuts in question. The diagonal raises the costs of $A$ and $B$ without raising that of $D$. It thus permits a comparison with one common bound on the three ranks.

\begin{proposition}\label{firstabp}
For $q=5,t=3$, the optimal common rank exponent for exact computation with at most two cuts is $7$. Three cuts suffice with exponent at most $3+\alpha_*<6.8727$, where
\[
 \sqrt{20-\alpha_*^2}+\sqrt{25-(\alpha_*-2)^2}=3+\alpha_*,
       \qquad 3.8726<\alpha_*<3.8727 .
\]
The same exact separation holds for the width of set-multilinear ABPs with the corresponding middle cuts and for the total width of sums of ordered programs.
\end{proposition}
\begin{proof}
For $z<7$ the last two right sides in \eqref{abppairs} exceed $7$. Direct expansion on $A$ attains $7$. In \eqref{abpupper} the last exponent strictly decreases with $\alpha$ and the first increases. Substitution of the rational endpoints and squaring give opposite signs for their difference. The endpoint group dimensions in \eqref{orders} have exponents at most $6.5$.
\end{proof}

\subsection{Sharp width and vertex counts}
For the sharp comparison take
\begin{equation}\label{graphparameters}
   29/5\le q<6,\qquad t=q-2,\qquad S=3q/2-1,\qquad U=q+2.
\end{equation}
The four dimensions are asymptotic to $d^S,d^{3+q/2},d^{S+2},d^{1+q/2}$, respectively.

\begin{theorem}[Two middle cuts]\label{twoabp}
For \eqref{graphparameters}, the least width of an exact set-multilinear ABP using at most two middle cuts is $d^{U+o(1)}$. The same holds for the total width of a sum of at most two ordered programs, or of arbitrarily many ordered programs using at most two middle cuts.
\end{theorem}
\begin{proof}
If $z<U$, then $z-t<4$, so the last two right sides of \eqref{abppairs} exceed $q+2$ and $4+\sqrt{q^2-16}$, respectively. The latter is at least $U$ for $q\ge5$. The order $2134$ and direct expansion on $A$ give the upper bound. The two endpoint dimensions $m_2$ and $m_4$ are both $o(d^U)$.
\end{proof}

For three cuts, a different flattening gives the error dependence directly.

\begin{theorem}[All middle cuts]\label{sharpabp}
For \eqref{graphparameters} in the exact and fixed-error settings above, the following hold.
\begin{enumerate}
\item The least total width of ordered programs is $(\lambda+o(1))m_1$. Three orders suffice.
\item At length four the minimum width is $(\lambda/2+o(1))m_1$. The least total vertex count at length four is $(\lambda+o(1))m_1$. Both statements hold for set-multilinear ABPs and for arbitrary affine edge labels when only the set-multilinear coefficients are tested.
\end{enumerate}
\end{theorem}

\begin{proof}
\emph{Upper bounds.}
In \eqref{abpupper} take $\alpha=389/100$. All three exponents are strictly below $S$. At $q=29/5$, the first is $7.69$ and the third is less than $2.207+5.484=7.691$. Their derivatives in $q$ are $1$ and $q/\sqrt{q^2-1.89^2}<3/2$, respectively. Hence all middle layer sizes are $o(m_1)$.

Retain $k_0=\lceil\lambda m_1\rceil$ coordinates of group one, projecting the entire decomposition accordingly. Over $\R,\C$ the relative squared error is $1-k_0/m_1$, since the first-vertex Gram matrix is a multiple of the identity. For exact computation retain all $m_1$ coordinates. The first two orders in \eqref{orders} have endpoint costs $o(m_1)$. The third uses $k_0$ vertices for the first group. This gives the upper bounds on total width and vertex count. To minimize the widest layer split the retained coordinates into two nearly equal sets. In the $D$ component use order $1324$ on one set and its reverse $4231$ on the other. Each middle rank remains $o(m_1)$. In parallel these four programs have first and third layer sizes at most $\lceil k_0/2\rceil+o(m_1)$.

\emph{A flattening adapted to the outer layers.}
A component on $D$ has vertices one and three on the same side. In an ordered program one of them lies at an end. We can therefore bound that component by slices, fixing a vector at one of these two vertices. Both vertices should remain intact in the flattening, but we can split the other vertices.
Flatten the five individual equality tensors by putting the endpoints at vertices $1,1,2,4,1$ of edges $1,2,3,4,13$, respectively, on the row side. In particular group one is entirely on the row side and group three entirely on the column side. Write
\[
  M_*= n_1 n_2 n_3 n_4 n_{13},\quad D_A=n_1n_3n_{13},\quad D_B=n_2n_4n_{13}.
\]
The target is an $M_*$ by $M_*$ permutation matrix. An $A$ product has matrix rank at most $n_2n_4=M_*/D_A$ by using the column indices at vertex two for its first factor and the row indices at vertex four for its second. A $B$ product similarly has rank at most $n_1n_3=M_*/D_B$. A slice at vertex $i=1,3$ has rank at most $M_*/m_i$. Thus for $r_A,r_B$ products of the first two kinds and $z_1,z_3$ such slices, matrix rank or singular value truncation gives
\begin{equation}\label{hybrid}
     \lambda\le \frac{r_A}{D_A}+\frac{r_B}{D_B}
                          +\frac{z_1}{m_1}+\frac{z_3}{m_3}.
\end{equation}

\emph{Ordered programs.}
Each ordered program with middle cut $D$ has group one or three at one end. Cutting at the adjacent layer bounds the corresponding slice count by its width. For the other orders use the middle layer. Hence $r_A+r_B+z_1+z_3$ is at most total width. All denominators in \eqref{hybrid} except $m_1$ are $\omega(m_1)$, proving part 1.

\emph{Arbitrary linear choices in four layers.}
For any layered length-four program with internal sizes $s_1,s_2,s_3$, the degree-four part uses only linear terms. At each middle vertex group the contributions by the subset of the two groups read first. For $A,B$ there are two choices of side each, so $r_A,r_B\le2s_2$. For $D$ the first or last pair is $\{1,3\}$. When group one is first, the first linear forms lie in the span of the labels from the source to the first layer projected to this group, of dimension at most $s_1$ after combining parallel edges. The suffix coefficients are independent of the chosen variable within that group. The same argument at the other end and for group three gives $z_1,z_3\le s_1+s_3$. Consequently
\[
 \lambda\le 2s_2(D_A^{-1}+D_B^{-1})+(s_1+s_3)(m_1^{-1}+m_3^{-1}).
\]
Bounding $s_1+s_3$ by twice the maximum width or by the vertex count proves part 2.
\end{proof}

Taking $q=29/5$ gives $U=7.8$ and $S=7.7$. The width bound for at most two cuts at positive error will follow from the same excluded pairs in \eqref{abppairs}.
Both ordered width comparisons also hold for sums of four-variable read-once oblivious ABPs. Replace $X_{i,j}$ by $z_i^{j-1}$. This identifies the coefficient tensor isometrically with the coefficient array of a polynomial in four variables. Conversely truncate each univariate edge label at degree $m_i-1$. Since each variable is read in just one layer, this projects the coefficient array onto the relevant box and cannot increase error. Replace the remaining powers by group variables.

\subsection{Arbitrary depth and the quadratic part}
Allow a directed acyclic graph with arbitrary affine edge labels, a single source and a single sink. For its output $F$ write $Q_1(x)$ for the homogeneous quadratic part after setting groups two through four to zero, and put
\[
           h(F)=\rk\big((x,y)\mapsto Q_1(x+y)-Q_1(x)-Q_1(y)\big).
\]
The polar form works in characteristic two as well. All coefficient requirements are on formal polynomials.

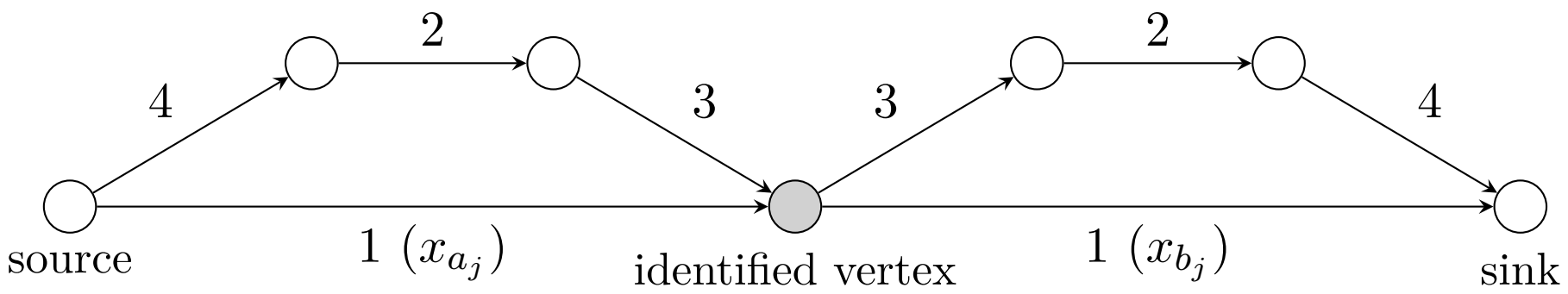
\begin{figure}[ht]
\centering
\begin{tikzpicture}[>=stealth,x=1.03cm,y=1cm,
 vtx/.style={circle,draw,minimum size=4mm,inner sep=0pt},
 every edge/.style={draw,->}]
 \node[vtx] (s) at (0,0) {};
 \node[vtx] (t) at (10.8,0) {};
 \node[vtx,fill=black!18] (m) at (5.4,0) {};
 \node[vtx] (a) at (1.8,1.1) {};
 \node[vtx] (b) at (3.6,1.1) {};
 \node[vtx] (c) at (7.2,1.1) {};
 \node[vtx] (d) at (9,1.1) {};
 \path (s) edge node[above left] {$4$} (a) (a) edge node[above] {$2$} (b)
 (b) edge node[above right] {$3$} (m) (m) edge node[above left] {$3$} (c)
 (c) edge node[above] {$2$} (d) (d) edge node[above right] {$4$} (t)
 (s) edge node[below] {$1\ (x_{a_j})$} (m) (m) edge node[below] {$1\ (x_{b_j})$} (t);
 \node[below] at (0,-.22) {\small source};
 \node[below] at (5.4,-.22) {\small identified vertex};
 \node[below] at (10.8,-.22) {\small sink};
\end{tikzpicture}
\caption{Edge numbers indicate variable groups. One path represents each three-edge segment. The original words are $1324$ and $4231$. The new words are $11$ and $423324$.}\label{fig:merge}
\end{figure}

\begin{theorem}\label{polar}
For \eqref{graphparameters}, impose relative error $\eps$ on the coefficients of monomials using one variable from each group. If the only other condition is $h(F)\le\lfloor\rho m_1\rfloor$, $0\le\rho\le1$, the minimum number of vertices is
\begin{equation}\label{polarcount}
                \big(\max\{\lambda/2,\lambda-\rho/2\}+o(1)\big)m_1.
\end{equation}
Requiring a set-multilinear quartic as output gives $(\lambda+o(1))m_1$ vertices. In particular, computing the whole polynomial exactly takes $(1+o(1))m_1$ vertices, and specifying only its set-multilinear coefficients takes $(1/2+o(1))m_1$.
\end{theorem}
\begin{proof}
The first and last linear choices occur together in the quadratic part. Their joint span bounds the number of slices. Number the $s$ vertices topologically. Write the adjacency matrix as $C+\sum_i L_i(X_i)$ with constant part $C$ and homogeneous linear parts $L_i$, all strictly upper triangular. Put $P=(I-C)^{-1}$. If $e,f$ denote the source and sink basis vectors, the contribution with successive group choices $i_1,\ldots,i_b$ is
\[
                  e^\top P L_{i_1}P\cdots L_{i_b}P f .
\]
Each $P$ sums the intervening constant paths, including the empty path. For the words with four distinct letters split after the second linear choice. For each fixed two-element prefix set sum over its two orders and independently over the two suffix orders. This gives $r_A,r_B\le2s$. For the remaining words the first or last pair is $\{1,3\}$. Words with group three at an end need at most $2s$ slices there. The other words use first-group forms in the span of the coordinates of
\[
                 u(x)=e^\top P L_1(x)P,\qquad v(x)=L_1(x)P f .
\]
Let $W_1$ be the image of $x\mapsto(u(x),v(x))$ and let $k=\dim W_1$. Its coordinate forms span a $k$-dimensional space, so $z_1\le k\le2s$.

We also have $Q_1(x)=u(x)v(x)$. On the direct sum of row and column spaces of dimension $s$ the form
$\cB((u,v),(u',v'))=uv'+u'v$ is nondegenerate. Its restriction to $W_1$ has rank $h(F)$, since pullback along a surjection preserves rank. Therefore
\[
       k-h(F)=\dim(W_1\cap W_1^\perp)\le 2s-k,\qquad
       z_1\le \min(2s,s+h(F)/2).
\]
We may assume $s=O(m_1)$. In \eqref{hybrid} all terms other than $z_1/m_1$ are $o(1)$. Thus $\lambda m_1-o(m_1)\le\min(2s,s+h(F)/2)$, which proves the lower bound.

For the upper bound take the forward and reverse $D$ programs from Theorem~\ref{sharpabp}. Identify
\[
             h_0=\min(\lfloor k_0/2\rfloor,\lfloor\rho m_1/2\rfloor)
\]
pairs of vertices, each pair consisting of a first-layer group-one vertex of the forward program and a last-layer group-one vertex of the reverse program. Apart from the source, sink and these identifications, the programs are disjoint. The reverse prefix, identified vertices and forward suffix occur in this topological order. Every new path has length two or six, as shown in Figure~\ref{fig:merge}. All labels are homogeneous linear forms. The target coefficients are unchanged. The new quadratic is $\sum_{j=1}^{h_0}x_{a_j}x_{b_j}$ with all $2h_0$ indices distinct, so its polar rank is $2h_0$. Including the $A,B$ programs uses at most $k_0-h_0+o(m_1)$ vertices. Without identifications the output is set-multilinear and attains the lower bound for $h(F)=0$.
\end{proof}

\section{Limits of the lower and upper bound methods}\label{sec:limits}
On the equal cycle with $a=b=1$, the directional test gives $2\sqrt3$ and the two-cut construction gives $2+\sqrt3$. We identify two distinct problems for which these bounds are sharp. The first allows tensor products of components on different cuts. The second asks for linear recovery on a full space of scalar functions.

\subsection{A relaxation by tensor products}\label{sec:relax}
\begin{definition}\label{def:product}
Keep the endpoints $(i,e)$ as separate tensor factors. In one summand choose fractions $\lambda_J\ge0$ with $\sum_J\lambda_J=1$. For each $J$ take a tensor $Z_J$ of endpoint dimensions at most $d^{\lambda_Jw_e+o(1)}$ and $J$-flattening rank at most $d^{\lambda_Ja_J+o(1)}$. Form $\bigotimes_J Z_J$ and apply a separate linear map at each endpoint to combine its factors into the prescribed output space. The relaxation allows a sum of $d^{o(1)}$ such tensors, with fractions depending on the summand and uniform exponent errors.
\end{definition}
The definition includes \eqref{decomp} by using one cut per summand. The final maps cannot jointly process different edges at a vertex. Such maps would allow the equal cycle to be produced by allocating half the logarithmic dimension at each vertex to each of $A,B$ and placing each edge entirely on the cut that keeps it intact. Indeed, two factors of dimension $d^{1/2+o(1)}$ from the same vertex in one portion can carry one full incident label if they are combined across edges.

Fix a side labeling $\sigma_J:V(G)\to\{0,1\}$ for each cut $J$ once and for all. Every pair of cuts uses these same labelings. The parties consist of all edge endpoints and two auxiliary parties $h_{J,0},h_{J,1}$ private to each cut. Write $h_J(i)=h_{J,\sigma_J(i)}$. For a spectral point $F$ on this full set put $\ell(u,v)=\log_2 F(E_{uv}(2))$. Concatenation gives the triangle inequality. Comparing $n^k$ with consecutive powers of two gives $\log_2 F(E_{uv}(n))=\ell(u,v)\log_2 n$. We will also use Euclidean distance for $\ell$. Define
\begin{align}
 V&=\sum_{e=ij}w_e\ell((i,e),(j,e)),\nonumber\\
 V_J&=\sum_{i,e\ni i} w_e\ell((i,e),h_J(i))
                  +a_J\ell(h_{J,0},h_{J,1}).\label{prices}
\end{align}
In an ordinary Euclidean system the normalized price is $H/\log d$, with $\ell$ the actual Euclidean distance. For a spectral point on the full party set we use $\log F/\log d$ and the induced $\ell$ above. The same two formulas apply in either normalization.

\begin{lemma}[Cost of a product]\label{fractioncost}
Fix a spectral point, or a Euclidean placement of the endpoints and auxiliary parties. In either normalization the target costs $V+o(1)$ and summand $l$ of Definition~\ref{def:product} costs at most
\begin{equation}\label{weightedcost}
                 \sum_J\lambda_{l,J} V_J+o(1).
\end{equation}
For Euclidean positions the bound is uniform in the ordinary system. In particular, if on a sequence of sizes
\begin{equation}\label{strictprod}
             V-\max_l\sum_J\lambda_{l,J} V_J\ge \beta>0 ,
\end{equation}
then each summand has a gap of at least $(\beta-o(1))\log d$ in $\log F$ or $H$, respectively. In particular exact representation is impossible there for all sufficiently large sizes.
\end{lemma}
\begin{proof}
Generate $Z_J$ between the two parties private to $J$. The internal equality tensor needs size at most $d^{\lambda_{l,J}a_J+o(1)}$ and the index sent to $(i,e)$ has size at most $d^{\lambda_{l,J}w_e+o(1)}$. Multiplying these representations and applying the endpoint maps proves \eqref{weightedcost}. For a fixed spectral point, take the logarithm of the ordinary sum inequality $F(\sum_l X_l)\le\sum_l F(X_l)$, which follows by restriction from a direct sum. For a Euclidean system, eliminate the auxiliary parties and apply \eqref{sum} on the output sites alone. The overhead is $o(\log d)$ in either case.
\end{proof}

\begin{theorem}[Exact spectral characterization]\label{spectral}
Over a fixed field, exact feasibility in Definition~\ref{def:product} is equivalent to
\begin{equation}\label{spec}
                        V\le\max_{J\in\cJ} V_J
                   \quad\text{for every spectral point }F.
\end{equation}
\end{theorem}
\begin{proof}
If the target has no edges it is a scalar and the assertion is immediate. Necessity is Lemma~\ref{fractioncost} for a fixed spectral point, since \eqref{weightedcost} is a convex combination up to $o(1)$. Conversely, a direct sum of the candidate networks can be raised to a large tensor power. Each word in its expansion specifies a fraction for every cut. The private parties ensure that factoring a word gives precisely the permitted product.

For sufficiency use strict spectral comparison \cite[Lemma~2.2]{EG}, a form of Strassen duality \cite{Strassen}. If nonzero $X,Y$ satisfy $F(X)<F(Y)$ for every spectral point on the given parties, some fixed $K$ copies of $Y^{\bo m}$ in direct sum restrict to $X^{\bo m}$ for every $m\ge1$. The following application uses the direct-sum expansion as in \cite[Section~12]{EG}.

First assume rational weights and budgets, with all edge weights positive. Take a large common multiple $k$ of their denominators. Let $Y_k$ have dimensions $2^{kw_e}$ on the target edges, with trivial auxiliary factors. Let $N_{J,k}$ be the product of equality tensors on the edges of \eqref{prices}, of dimensions $2^{kw_e}$ on the endpoint edges and $2^{ka_J}$ between the auxiliary parties. By \eqref{spec},
\[
      F(Y_k)\le\max_J F(N_{J,k})<
                    F\left(\bigoplus_{J\in\cJ} (N_{J,k}\oplus N_{J,k})\right).
\]
Apply strict comparison and expand the direct sum. The result is a sum of at most $K_k(2|\cJ|)^m$ local images of products indexed by words of length $m$. In a word with $m_J$ occurrences of $J$, the two private parties for $J$ apply linear functionals involving only those occurrences. This gives a tensor of $J$ rank at most $2^{km_Ja_J}$ and endpoint dimensions $2^{km_Jw_e}$. All remaining maps are exactly the endpoint maps of Definition~\ref{def:product}. Thus the fractions are $m_J/m$.

Take the least positive $m$ covering all target dimensions, so $km=(1+o(1))\log_2 d$ for fixed $k$. Truncate each alphabet at both endpoints. The exponent cost of the number of summands is at most $\log_2(2|\cJ|)/k+o(1)$. Taking increasing $k$ at successive size thresholds absorbs the constants $K_k$.

For general weights choose strictly larger rational $w'_e$ tending to $w_e$. The triangle inequality gives
\[
 \ell((i,e),(j,e))-\ell((i,e),h_J(i))-\ell((j,e),h_J(j))
 \le\ind_{e\in\partial J}\,\ell(h_{J,0},h_{J,1}).
\]
Thus \eqref{spec} persists if rational $a'_J$ are chosen just above $a_J+\sum_e(w'_e-w_e)$. For each such choice $m=\lceil\log_2 d/k\rceil$ eventually suffices, also for originally zero weights. Diagonal selection proves the claim.
\end{proof}

\subsection{When directions suffice}
Throughout this subsection each edge crosses at most two allowed cuts. Write $u_J$ for the weight crossing only $J$. Join $J$ to $K$ in a graph $\cI$ on the cuts if their common crossing weight is positive. For each such pair use $t=t_{JK}$ for the total weight of common edges whose endpoints have bit pairs $00,11$ under $(\sigma_J,\sigma_K)$, and $z=z_{JK}$ for those with pairs $01,10$. Choose
\begin{equation}\label{choice}
 (x_{JK},x_{KJ})\in[0,t+z]^2,\qquad
                  x_{JK}^2+x_{KJ}^2\le 2(t^2+z^2).
\end{equation}
Consider the simultaneous strict inequalities
\begin{equation}\label{allocate}
                 u_J+\sum_{K:JK\in E(\cI)} x_{JK}>a_J
                           \qquad(J\in\cJ).
\end{equation}

\begin{theorem}\label{forest}
Suppose every edge crosses at most two allowed cuts. If \eqref{choice}--\eqref{allocate} have no solution, the relaxation is exactly feasible. Conversely, if $\cI$ is a forest or every adjacent pair has $t_{JK}=z_{JK}$, any solution gives a Euclidean placement with $V>\max_J V_J$, excluding exact feasibility.
\end{theorem}
\begin{proof}
Suppose a spectral point has $V>V_J$ for every $J$. Then $l_J=\ell(h_{J,0},h_{J,1})>0$ by the triangle inequality. Define
\[
  s_{Je}=\frac{w_e}{l_J}
   \big(\ell((i,e),(j,e))-\ell((i,e),h_J(i))-\ell((j,e),h_J(j))\big).
\]
We have $s_{Je}\le w_e\ind_{e\in\partial J}$ and $\sum_e s_{Je}>a_J$. For the common edges of $J,K$ let $x,y$ be the positive parts of the sums of $s_{Je},s_{Ke}$ over these edges. They satisfy \eqref{choice}. Otherwise, since $x,y\le t+z$, there would be a point $(x',y')$ on the open crossing arc with $x'<x,y'<y$. Indeed both $x,y$ would exceed $|t-z|$, and one can take $x'$ slightly below $x$. Use the integral two-cut construction on just these common edges with exponents $x',y'$. At this same spectral point both summands would cost less than their target by $\Omega(\log d)$, by generating them at the indicated parties. The sum adds at most $\log 2$ in log spectral value, a contradiction. If $tz=0$ the square already lies in the disk. These choices satisfy \eqref{allocate}, proving the first assertion by Theorem~\ref{spectral}.

Conversely enlarge each feasible pair coordinatewise to the upper arc, including its endpoints. It can be realized as
\[
               x_{JK}=\norm{U+V'},\quad x_{KJ}=\norm{U-V'},
               \qquad \norm U=t,\quad \norm{V'}=z.
\]
Take the endpoint on side $0$ of $J$ as the positive end of each edge in the two bundles. Its contribution has the same sign at $K$ for the $t$ bundle and the opposite sign for the $z$ bundle. The resulting vectors at $J,K$ are $U+V'$ and $U-V'$. For a forest choose one unit direction at each root, and rotate each pair so that its parent resultant points in the prescribed direction. Its other resultant fixes the child direction. Zero resultants impose no constraint. If all $t=z$, the two resultants are perpendicular, so assign pairwise orthogonal directions to the cuts, also in the presence of cycles. Align all singly crossing edges with the corresponding directions. By \eqref{allocate} every cut now has a strict gap. By Lemma~\ref{directions} the two parties of each cut can be placed so $V_J<V$, with all endpoint positions common. Lemma~\ref{fractioncost} rules out exact feasibility.
\end{proof}

More generally, the same exclusion works if the enlarged pairs admit a positive semidefinite completion of the Gram matrix of unit vectors $v_J$ with
\[
 \ip{v_J}{v_K}=\frac{t_{JK}^2-z_{JK}^2}{x_{JK}x_{KJ}}
 \qquad (JK\in E(\cI),\ x_{JK}x_{KJ}>0).
\]
Indeed take $2U=x_{JK}v_J+x_{KJ}v_K$ and $2V'=x_{JK}v_J-x_{KJ}v_K$. Equation~\eqref{choice} on the arc gives the required lengths $t_{JK},z_{JK}$. If either resultant vanishes, these formulas work without prescribing the inner product. Reversing a cut exchanges $t$ and $z$ at \emph{every} incident pair, which is exactly the effect of negating its vector.

For example, take the three singleton cuts of a unit-weight triangle. With singleton sides labeled $0$, all three prescribed inner products at $x_{JK}=x_{KJ}=1$ are $-1$. The product of the signs is invariant under global relabeling. Independent choices for each pair could incorrectly make all three inner products $+1$. In fact, for unit edge directions $u,v,w$ oriented cyclically, the squared norms of the three resultants sum to
\[
       \norm{u-v}^2+\norm{v-w}^2+\norm{w-u}^2
           =9-\norm{u+v+w}^2\le9.
\]
Thus no common directions give three norms exceeding $1.9$, despite the pairwise sums of $2$.

\begin{corollary}\label{relaxedcycle}
In the range $a<p,b<q$ the least third exponent in the exact relaxation is
\[
                           C_{\mix}=h_p(a)+h_q(b).
\]
\end{corollary}
\begin{proof}
The graph $\cI$ is the path $A,D,B$. Subject to strict excess on $A,B$, the suprema of the contributions to $D$ are $h_p(a)$ and $h_q(b)$ independently. Thus \eqref{allocate} has a solution precisely for $c<C_{\mix}$.
\end{proof}

In particular, even allowing arbitrary spectral points in the comparison \eqref{prices} cannot improve the common-direction bound on a four-cycle. This limitation applies to that comparison, which estimates each component using only its format and its one rank bound.

\subsection{The number and fractions of summands}
\begin{proposition}\label{count}
The relaxation is unchanged if the number of summands is bounded by any prescribed integer function tending to infinity. If all open cuts except $J$ admit a simultaneous strict violation of \eqref{direction}, every exact representation in the relaxation has $\max_l\lambda_{l,J}\to1$.
\end{proposition}
\begin{proof}
For $m$ cuts and a prescribed bound $h(d)\to\infty$, take $k\to\infty$ with $(k+1)^m\le h(d)$. Group summands by the integers $\lfloor k\lambda_J\rfloor$, choosing representative fractions in each group. Padding the dimensions and ranks to the largest in a group costs $O(1/k)+o(1)$ in each exponent.

If the target has no edges, it is a scalar and one summand suffices. Otherwise, to combine $t$ summands of one group, take at each cut the direct sum of its $t$ tensors, carrying the summand index on every endpoint. Dimensions and ranks grow by factors at most $t$. On their product, each endpoint map checks that all cut indices agree and then applies that summand's map, giving zero on disagreement. Each cut has a common index at all endpoints, so the result is exactly the desired sum. The exponent overhead is $o(1)$.

For the second assertion use the common violating directions. Place both parties for $J$ at the origin. By the construction in Lemma~\ref{directions} the auxiliary positions satisfy
\begin{equation}\label{forced}
       V_J=V,\qquad V_K\le V-\beta\quad(K\ne J)
\end{equation}
for some $\beta>0$ independent of size. Hence on any subsequence with $\max_l\lambda_{l,J}\le1-\tau$, $\tau>0$, the left side of \eqref{strictprod} is at least $\beta\tau$. Apply Lemma~\ref{fractioncost}.
\end{proof}

If each pair among three cuts fails the direction test strictly, exact feasibility in \eqref{decomp} is equivalent to exact feasibility in the relaxation with at most three summands. One implication is immediate. In the other direction three \emph{distinct} summands must have fractions tending to one on the three respective cuts. All other factors in each summand have ambient rank $d^{o(1)}$ across its dominant cut, and the endpoint maps preserve this bound. The argument applies in particular to $(1,1,3.6)$.

\subsection{Universal linear interpolation}\label{sec:interp}
We now ask what the coefficient identities alone can achieve. Fix a space of scalar functions and a target linear functional on it. A recovery formula is a finite linear combination of allowed observations that agrees with the target on the entire space. Its coefficients may depend on the weights and cutoffs but not on the input function. The second problem below permits mixed collisions between two sets of four points.

Let $M\to\infty$, and let positive integers $H\le G$ satisfy $H/M\to P^2$, $G/M\to Q^2$, with $0<P\le Q$. These are single-edge weights, so $p=2P,q=2Q$ for the alternating cycle. Work over $\C$. Budgets $a,b,c$ are nonnegative. A triple is feasible if, for every sufficiently large $M$, there is a formula whose observations on $A,B,D$ cost at most $a+o(1),b+o(1),c+o(1)$, respectively, uniformly over the observations used.

\paragraph{Bivariate polynomials.}
For all polynomials $S(x,y)$ of bidegree at most $(4H,4G)$, recover $S(1,0)$ by linear combinations of coefficients at the origin of
\[
            S(x,y),\quad S(1+x,1+y),\quad x^{4H}y^{4G}S(1/x,1/y).
\]
These expansions correspond to $A,B,D$. The cost of reading index $(i,j)$ is $\sqrt{i/M}+\sqrt{j/M}$. The product of two crossing polynomials, with the second parameter reversed by $y\mapsto1-y$, motivates these expansions. The recovery condition is imposed on the full space of bivariate polynomials of the given bidegree.

\paragraph{Eight points.}
At vertex $i$ place two labeled points $p_i,q_i$ of respective integer weights $H,G$. For each point $z$ denote its weight by $h_z$. Let $\mathcal R_{\mathrm{M}}$ consist of rational functions $R$ with no denominator factors other than differences of coordinates, satisfying the following covariance and collision conditions. Require
\begin{equation}\label{mobius}
    R((\phi(z))_z)= R((z)_z)\prod_z \phi'(z)^{-h_z}
\end{equation}
for every fractional linear map $\phi$. For any cluster $C$ set $z_j=z_*+\tau u_j$ for $j\in C$, with distinct offsets and center away from the other points. A coefficient of degree $l$ in $\tau$ has energy $E=l+\sum_{j\in C}h_j$. Require negative-energy coefficients to vanish. For two points, using their difference as parameter, the coefficient of energy zero must be independent of the collision center. A singleton stays fixed with its original weight as energy.

The target is the joint energy-zero coefficient for the pairs $p_1p_4,p_2p_3,q_1q_2,q_3q_4$ at four distinct centers. For each cut one may choose either side, partition its four points into clusters, and take any joint Laurent coefficient at distinct centers with independent parameters. Its cost is $\sum_C\sqrt{E_C/M}$. Linear functionals of the remaining variables and offsets are allowed. Neither model charges for the number of observations or the magnitudes of the scalar coefficients.

The full M\"obius covariance law is an assumption on $\mathcal R_{\mathrm{M}}$. Write $\mathcal R_{\mathrm{aff}}$ for the space obtained by requiring \eqref{mobius} only for $\phi(z)=\alpha z+\beta$, $\alpha\ne0$, with all collision conditions unchanged. Then $\mathcal R_{\mathrm{M}}\subseteq\mathcal R_{\mathrm{aff}}$. Both are finite dimensional at fixed weights. Indeed the pair bounds allow the common denominator $\prod_{r<s}(z_r-z_s)^{h_r+h_s}$, where $z_1,\ldots,z_8$ enumerate the eight points. Dilation gives total degree $-\sum_r h_r$ for $R$, so the numerator has bounded degree.

\begin{theorem}\label{interp}
For universal linear recovery on the full bivariate polynomial space and on $\mathcal R_{\mathrm{M}}$, the least third budget is as follows.
\begin{enumerate}
\item If $0\le b\le a<2P$, it is $2Q+\sqrt{4P^2-a^2}$. For $H=G$ and $a,b<2P$ it is $2P+\sqrt{4P^2-\max(a,b)^2}$.
\item Suppose
\begin{equation}\label{interprange}
  0<a<6P/5,\quad a<b\le 3a/2,\quad
  f=\sqrt{4P^2-a^2},\qquad g=\sqrt{4Q^2-(b-a)^2}>3P+f/2.
\end{equation}
Then it is $f+g$. This value is strictly less than both two-cut thresholds of the corresponding alternating cycle.
\end{enumerate}
In particular the universal threshold at the parameters of Theorem~\ref{main3} is $\sqrt3+\sqrt{63}/2$.
\end{theorem}

The proof in Appendix~\ref{app:interpolation} separates the two directions. A homogeneous component at each of two triples turns a bivariate formula into eight-point observations. For the lower bound we construct a rational function on which all allowed observations vanish and the target is one. Two products of mixed differences ensure this vanishing also for clusters that contain both kinds of points.

\begin{corollary}[Affine covariance]\label{affine}
The thresholds of Theorem~\ref{interp} also hold for universal recovery on $\mathcal R_{\mathrm{aff}}$.
\end{corollary}
\begin{proof}
The reduction in Section~\ref{sec:triples} uses the pair pole bounds, center independence of the energy-zero pair coefficients and finite dimensionality. These hold on $\mathcal R_{\mathrm{aff}}$, so the same upper bounds apply. A formula valid on $\mathcal R_{\mathrm{aff}}$ restricts to one on $\mathcal R_{\mathrm{M}}$. The lower bounds therefore follow from Theorem~\ref{interp}.
\end{proof}

\paragraph{Scope of the lower bounds.}
At fixed weights let $\mathcal W$ be the finite-dimensional span of the matrix elements under consideration. Let $\mathcal O$ be the allowed linear observations and $\Lambda$ the target functional on that space. Linear recovery on $\mathcal W$ is possible exactly when
\[
        \mathcal W\cap\bigcap_{L\in\mathcal O}\ker L
                  \ \subseteq\ \ker\Lambda .
\]
Indeed, on a finite-dimensional space the annihilator of the common kernel is the span of the restricted functionals. A witness in the full scalar space need not lie in $\mathcal W$. Moreover, even the fixed-energy fermionic correlations need not satisfy the full covariance law \eqref{mobius}, as shown in Section~\ref{sec:wick}. The scalar thresholds do not exclude identities tailored to these matrix elements or to the coefficients in Appendix~\ref{app:cross}. They give no converse for arbitrary tensor decompositions.

\subsection{The interval left by the two methods}\label{sec:interval}
On the equal cycle let $x=\max(a,b)<2$. The results above give the comparison
\begin{equation}\label{methods}
 \underbrace{\sqrt{4-a^2}+\sqrt{4-b^2}}_{\text{tensor-product relaxation}}
 \ \le\ C_3(a,b)\ \le\
 \underbrace{2+\sqrt{4-x^2}}_{\text{full scalar spaces}} .
\end{equation}
The left endpoint is the exact relaxed optimum by Corollary~\ref{relaxedcycle}. The right endpoint is a feasible two-cut bound for tensors. Independently, at $H=G$ it equals the universal recovery threshold in Theorem~\ref{interp} and Corollary~\ref{affine}. The tensor upper bound follows directly from \eqref{pair}.

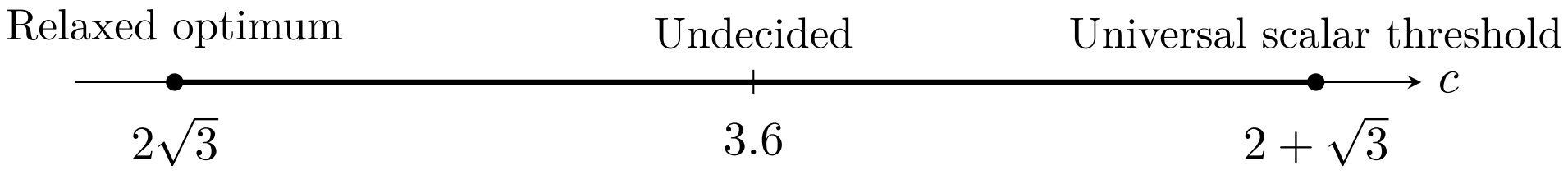
\begin{figure}[ht]
\centering
\begin{tikzpicture}[x=1cm,y=1cm,>=stealth]
 \draw[thick] (0,0)--(9.2,0);
 \draw[->] (9.2,0)--(10.05,0) node[right] {$c$};
 \draw (-.8,0)--(0,0);
 \draw[very thick] (0,0)--(9.2,0);
 \fill (0,0) circle (2pt) node[below=4pt] {$2\sqrt 3$};
 \fill (9.2,0) circle (2pt) node[below=4pt] {$2+\sqrt 3$};
 \draw (4.6662,.10)--(4.6662,-.10) node[below=3pt] {$3.6$};
 \node[above=4pt] at (0,0) {\small Relaxed optimum};
 \node[above=4pt] at (4.6662,0) {\small Undecided};
 \node[above=4pt] at (9.2,0) {\small Universal scalar threshold};
\end{tikzpicture}
\caption{The equal cycle with $a=b=1$. The marked interval contains the least third exponent in \eqref{decomp}. The scalar threshold concerns universal linear recovery.}\label{fig:interval}
\end{figure}

\paragraph{From identities to approximation.}
An exact decomposition can use very large components which nearly cancel. If it misses its target by even a small norm, its price need no longer equal the target price. The issue is therefore whether a sum that costs substantially less than the target can still have significant overlap with it. We first isolate the norm arguments that do not require a price comparison. We then use the gaps already computed in Part I to answer this question for shared labels.

\clearpage
\part{Approximation and Robustness}\label{part:approx}
\section{Approximation without spectral bounds}\label{sec:elem}
Work over $\R$ or $\C$. We measure relative error by $\norm{Y-X}/\norm Y$ for $Y\ne0$. Put
\[
 \gamma(X,Y)=\frac{|\ip{X}{Y}|}{\norm X\norm Y},\qquad \gamma(0,Y)=0,
\]
where the norm is Frobenius and the inner product on complex tensors is Hermitian. Minimizing $\norm{Y-\alpha X}^2$ over $\alpha$ gives $(1-\gamma^2)\norm Y^2$. We use suprema for correlation and infima for errors without assuming that sums of low-rank sets are closed.
In particular, a relative error at most $\eps<1$ implies $\gamma^2\ge 1-\eps^2$. Several estimates below apply at each size, so they also rule out approximations on subsequences.

\subsection{Removing cuts by projection}\label{sec:remove}
For a tensor $Y$, write $K_r^J(Y)$ for the sum of the largest $r$ squared singular values on $J$, padding by zeros. If one side $U$ of a cut is contained in a side of every other remaining cut, project the approximation on the $U$ factors onto the orthogonal complement of its $r_U$ left vectors. The projection $P$ kills this component and does not increase the other ranks. Orthogonality gives
\begin{equation}\label{remove}
 \norm{Y-PX}^2\le\norm{Y-X}^2+\norm{(I-P)Y}^2
                   \le\norm{Y-X}^2+K_{r_U}^U(Y).
\end{equation}
Repeat with $Y$ unchanged. For a pairwise compatible family (each pair has an empty intersection of two sides), take sides avoiding a fixed vertex and proceed in order of increasing size. These sides are laminar. Thus
\[
         \norm{Y}^2-\norm{Y-X}^2\le \sum_{J\in\cJ} K_{r_J}^J(Y).
\]
For graph tensors the minimum total number of products for a nonempty compatible family is $\lceil(1-\eps^2)\min_J N_J\rceil$, since $K_r^J(T_G)\le r\norm{T_G}^2/N_J$ and truncating the smallest flattening attains the bound. The argument also holds for independent labels shared by more than two vertices.

\subsection{From overlap to vanishing error}
A uniform label shared by the vertices in $e\ne\varnothing$ is the tensor $\sum_{a=1}^m\bigotimes_{i\in e}e_a$. These vertices are its \emph{readers}. A \emph{flat target} is a product of independent uniform labels grouped by vertex.
\begin{lemma}[Averaging]\label{avg}
For a flat target $Y$ and a sum $X$ of correlation $\gamma>0$, there is an approximation with each cut rank bound multiplied by at most $l$ and relative squared error at most
\begin{equation}\label{averaging}
                            (\gamma^{-2}-1)/l
\end{equation}
for every positive integer $l$.
\end{lemma}
\begin{proof}
For each label independently, choose independent uniform signs for each letter at all but one of its readers. Use their product at the remaining reader. Then permute its alphabet uniformly and simultaneously at all readers. This local orthogonal action averages to the projection onto the line spanned by $Y$. Inconsistent coordinates have an unmatched sign, and consistent coordinates are averaged uniformly. The argument includes singleton labels, for which the permutation suffices. Scale $X$ to have mean $Y$. Every sample has squared norm $\gamma^{-2}\norm Y^2$, so averaging $l$ independent samples gives expected relative squared error \eqref{averaging}. The samples are local images and ranks are subadditive.
\end{proof}

Thus $d^{-o(1)}$ correlation suffices for vanishing error at the same exponents, by taking $l=\lceil\gamma^{-2}\log d\rceil$. In particular the region is independent of the positive tolerance. When \eqref{remove} is applied repeatedly to a flat target, each removed cut below its direct exponent costs $o(1)$ relative energy. If any removed cut reaches its direct exponent, it suffices alone. Otherwise the remaining family has precisely the same fixed-positive-error feasibility question. This reduces families leaving just two cuts to a two-cut problem.

\subsection{Components with bounded norm}\label{sec:norm}
For a flat target $Y$, write $N_J$ for the product of sizes of the labels crossing $J$. For $X$ as in \eqref{decomp} with $X\ne0$, the equal nonzero singular values give
\begin{equation}\label{cancel}
   \gamma(X,Y)\le
       \sum_J \sqrt{r_J/N_J}\,\frac{\norm{X_J}}{\norm X}.
\end{equation}
Indeed the best correlation of a matrix of rank at most $r$ with the target on cut $J$ is $\min(1,\sqrt{r/N_J})$. Call a component norm-bounded if $\norm{X_J}\le d^{o(1)}\norm Y$. This allows arbitrary cancellation within the component.

\begin{proposition}\label{deletion}
Suppose a specified subset of the open cuts must be norm-bounded. At fixed relative error $0<\eps<1$, feasibility is equivalent to at least one of the following conditions.
\begin{enumerate}
\item A specified cut reaches its direct exponent.
\item The budgets are feasible after closing all specified cuts.
\end{enumerate}
\end{proposition}
\begin{proof}
Either condition suffices by direct expansion or omission. If the first fails, the specified components have total inner product $o(\norm{Y}^2)$ with the target, by the individual bounds in \eqref{cancel}. The remaining sum has norm at most $d^{o(1)}\norm{Y}$ and inner product of magnitude at least $(1-\eps-o(1))\norm{Y}^2$. Apply \eqref{averaging}.
\end{proof}

\subsection{Compressing one vertex}\label{sec:compress}
A different projection gives a second obstruction on the cycle. Compressing vertex one to $k$ dimensions makes $A$ and $B$ products into only $k$ slices each, at different vertices. The $D$ flattening still has many orthogonal rows. To retain both advantages we choose the compression with nearly uniform partial Gram matrices.

For a three-component approximation to $T$, say it retains relative energy $\theta$ if
$\norm{T-X}^2\le(1-\theta)\norm T^2$.
\begin{lemma}\label{compression}
For $1\le k\le n_1n_2$,
\begin{equation}\label{rect}
 \theta\le \frac{r_D}{k n_3n_4}+
 \frac{r_A}{n_3}\left(\frac{k}{n_2}+\frac1{n_1}\right)+
 \frac{r_B}{n_4}\left(\frac{k}{n_1}+\frac1{n_2}\right).
\end{equation}
For equal edge dimensions $d$ this improves to
\[
                  \theta\le r_D/(kd^2)+k(r_A+r_B)/d^2 .
\]
\end{lemma}
\begin{proof}
We may complexify a real approximation. Let $m=\min(n_1,n_2)$ and $n=\max(n_1,n_2)$. First assume $n_1=m$. For $0\le j<n$, $0\le u<m$ define $m$ by $n$ matrices
\[
     G_{j,u}(i,l)=m^{-1/2}e^{2\pi\mathrm i ui/m}\ind_{l=i+j\bmod n},
                       \quad 0\le i<m,\quad 0\le l<n.
\]
Disjoint translates and character orthogonality give an orthonormal basis. Each row Gram matrix is $I/m$, and each column Gram matrix has diagonal $1/m$ on an interval of $m$ cyclically consecutive positions and zero elsewhere. Write $k=hn+r$, $0\le r<n$. Take all translates at the first $h$ phases. If $r>0$ take at phase $h$ those $j$ satisfying
\[
                      \lfloor(j+1)r/n\rfloor-\lfloor jr/n\rfloor=1.
\]
Every cyclic interval of length $m$ contains at most $\lceil mr/n\rceil$ additional translates by telescoping the periodic difference sequence. The row Gram sum is $(k/m)I$ and the column Gram sum has operator norm at most $k/n+1/m$. For square matrices both sums are $(k/m)I$. Transpose the construction when $n_2=m<n_1$.

Apply the same random signed row and column permutations to all $k$ matrices, independently on the two sides, and use their conjugate coordinate vectors as rows of $U$. Sign and permutation averaging give $\E U^*U=kI/(n_1n_2)$. Compress the first vertex by $U$. The $D$ flattening of $T$ is a permutation, so the compressed target has $k n_3 n_4$ orthonormal rows. The expected squared error is multiplied by $k/(n_1 n_2)$, and some choice does not increase relative error.

Index the selected matrices by $s$. Up to transposition or conjugation the unnormalized marginal matrices at vertices two and four are
\[
          n_4\left(\sum_s G_s^*G_s\right)\otimes I_{n_3},
             \qquad n_3 I_{n_4}\otimes\left(\sum_s G_sG_s^*\right).
\]
Indeed summing over the remaining indices at vertex two fixes its second index across the two copies and gives a free sum over the fourth label, leaving $\sum_{s,i}\overline{G_s(i,j)}G_s(i,j')$. The other calculation interchanges the two edge indices.

Split the $A,B$ components according to the compressed index. They now use at most $kr_A,kr_B$ slices at vertices two and four, respectively. Project these slices out as in \eqref{remove}. The energy losses are bounded by the slice counts times the corresponding marginal operator norms. The remaining approximation has $D$ rank at most $r_D$, and the $D$ operator norm of the compressed target is one. Thus at most $r_D$ additional energy is retained. Divide by $kn_3n_4$ and apply the Gram bounds.
\end{proof}

\begin{corollary}\label{linearcor}
For $a<p,b<q$ and fixed positive correlation it is necessary that
\begin{equation}\label{linear}
                    c\ge W-\max\{0,a-p_0,b-q_0\}.
\end{equation}
For equal dimensions $d$, if $r_A+r_B=o(d^2)$ and $\theta$ is bounded below by $\theta_0>0$, then $(1+r_A+r_B)r_D=\Omega_{\theta_0}(d^4)$.
\end{corollary}
\begin{proof}
First scale along the approximating line to retain energy $\theta=\gamma^2$.
By relabeling, let $w_1\le w_3$ and $w_2\le w_4$ meet at vertex one. Set
\[
              \kappa=\min\{w_1+w_2,w_2+w_3-a,w_1+w_4-b\}.
\]
When $\kappa>0$, choose $k=\lfloor d^x\rfloor$ with $0<x<\kappa$. The two last terms in \eqref{rect} vanish asymptotically, using $a<p,b<q$ also for their constant parts. Positive retained energy requires $c\ge w_3+w_4+x$. Send $x$ up to $\kappa$.

If $s=a-w_2-w_3\ge0$ then $s<w_1-w_2$. Multiply both target and approximation by an independent equality tensor of dimension $\lfloor d^{s+\xi}\rfloor$ on edge two. This adds $s+\xi$ to $w_2,b,c$ and preserves relative error. As $w_1+w_4-b-s>w_1-w_2-s>0$, for sufficiently small $\xi>0$ the new minimum is $\xi$. The positive-minimum calculation did not require the chosen ordering of weights. It gives $c+s+\xi\ge w_3+w_4+\xi$. The original $\kappa$ was $-s$. If instead $w_1+w_4-b\le0$, exchange the pairs. Finally $w_3+w_4+\kappa=W-\max\{0,a-p_0,b-q_0\}$.

For the finite equal-dimension assertion choose $k=\lfloor\theta_0 d^2/(2(1+r_A+r_B))\rfloor$. It tends to infinity, and $k(r_A+r_B)/d^2\le\theta_0/2$. Lemma~\ref{compression} gives $r_D\ge k d^2\theta_0/2$.
\end{proof}

\begin{proposition}[Separation from the relaxation]\label{distance}
On the equal cycle $(a,b,c)=(9/5,9/5,7/4)$ is impossible in \eqref{decomp} even with fixed positive correlation. Every representation in Definition~\ref{def:product} with this correlation satisfies
\begin{equation}\label{distancebound}
         \liminf_{d\to\infty}\max_l(1-\max_J\lambda_{l,J})\ge 1/11 ,
\end{equation}
where $l$ indexes the summands of Definition~\ref{def:product}.
\end{proposition}
\begin{proof}
Equation~\eqref{linear} requires $c\ge11/5$ in the original problem.
If on a subsequence every summand has some fraction at least $1-\tau$ for fixed $\tau<1/11$, group it by that cut. Bound all other factors on that cut by the ambient dimension, of exponent at most four times their fraction. Endpoint maps are local on every cut. After summation the resulting ordinary exponents are at most
\[
           9/5+(11/5)\tau<2,\quad 9/5+(11/5)\tau<2,\quad
                           7/4+(9/4)\tau<2 .
\]
This contradicts Lemma~\ref{compression} with $k=1$ on that subsequence.
\end{proof}

\paragraph{A finite variational formula.}
For arbitrary dimensions there is an equivalent matrix problem. Write
$\Pi(e_{ij}\otimes e_{kl})=e_{jk}\otimes e_{li}$ and let $\sigma$ exchange the two input factors. For fixed ranks the infimum relative squared error equals
\begin{equation}\label{variational}
 \frac1{n_1 n_2 n_3 n_4}\inf \sum_{j>r_D}
 s_j^2\left(\Pi-\sum_{h\le r_A} L_h\otimes M_h
                 -\sum_{h\le r_B}(L'_h\otimes M'_h)\sigma\right),
\end{equation}
where $s_j$ are decreasing singular values and the infimum is over arbitrary maps of compatible sizes. Indeed these are exactly the first two components in the $D$ flattening. Singular value truncation optimizes the third.

\subsection{Projection onto symmetric traceless matrices}
\begin{proposition}\label{tracefree}
For real $d$ by $d$ matrices let $P$ be the orthogonal projection onto symmetric traceless matrices, and write $C_d=P^{\otimes4}T_d$ for the projected equal cycle. The fixed positive error exponent regions of $C_d$ and $T_d$ are identical, including any specified closed cuts. Single-vertex slices of total width $o(d^2)$ do not change either region.
\end{proposition}
\begin{proof}
First, $\norm{C_d}/\norm{T_d}\to1/4$. Indeed in $\ip{T_d}{P^{\otimes4}T_d}$ expand each projection as the average of identity and transposition minus the projection $\Pi_I$ onto $I/\sqrt d$. With no trace projection the unchanged term contributes $d^4/16$. Any nonempty set of transpositions forces an identification of two distinct edge labels in the first copy. To see it, write the two incident labels in the second copy as the original pair in the chosen order. Consistency across an edge incident to a transposition identifies its two proposed values, distinct formal labels even when both endpoints are transposed. These terms contribute $O(d^3)$.

In a term with a trace projection at one vertex, let $Q$ be the product of the operators at the other vertices. Since $\Pi_I=\Pi_I^*\Pi_I$ commutes with the contraction $Q$,
\[
  |\ip{T_d}{\Pi_I Q T_d}|=|\ip{\Pi_I T_d}{Q\Pi_I T_d}|
       \le \norm{\Pi_I T_d}^2=d^{-2}\norm{T_d}^2=d^2 .
\]
The single-vertex flattening has $d^2$ equal singular values, so $\Pi_I$ retains $d^{-2}$ of the energy. Summing the bounded number of terms proves the norm estimate.

The single-vertex marginal of $C_d$ is scalar on the symmetric traceless subspace. Its quadratic form is invariant under orthogonal conjugation. Diagonalize, then use permutation invariance of quadratic forms on the zero-sum hyperplane to see that it is proportional to the squared norm. The subspace has dimension $(d-1)(d+2)/2$. Thus \eqref{remove} eliminates the stated slices at $o(1)$ cost for both targets. We may first project an approximation to $C_d$ into the subspace, since the projection is local. It then has the same inner product with $C_d$ and $T_d$. Hence fixed positive correlation transfers from $C_d$ to $T_d$. In the other direction first use \eqref{averaging} for $T_d$ to make the relative error vanish, then apply $P^{\otimes4}$. All these operations preserve the cut exponents.
\end{proof}

\subsection{Entropy substitution for any family of cuts}\label{sec:entropy}
The following reduction preserves all cut budgets without requiring an explicit solution for flat tensors. A hyperedge may now have any positive number of readers. Let $p_e$ be finite probability vectors, omitting zero probabilities, and form the unit tensor
\[
          Y=\bigotimes_e\sum_a\sqrt{p_e(a)}
                             \bigotimes_{i\in e} e_a .
\]
The factors at each vertex are grouped as before. Fix a nonempty family of bipartitions. Write $\Gamma(Y;\mathbf r)$ for the supremum of squared correlation with \eqref{decomp} (zero if only zero is available), and $\Gamma_{\mathbf m}(\mathbf r)$ for the flat target of alphabet sizes $\mathbf m$.

\begin{lemma}\label{resize}
In passing from flat sizes $\mathbf m$ to $\mathbf m'$, one can maintain at least the original supremum of squared correlation by multiplying each $r_J$ by
\[
                  \prod_{e\in\partial J}\max\{1,\lceil m'_e/m_e\rceil\}.
\]
\end{lemma}
\begin{proof}
Multiply the target and approximation by independent flat labels with the indicated enlargement factors. Only crossing labels multiply a given rank. From the resulting sizes $l_e$ restrict each label to a uniformly chosen $m'_e$-subset, independently across edges and synchronously at all readers. The target retains exactly a proportion $\prod_e m'_e/l_e$ of its energy. An error coordinate may use several different letters on one edge. Its probability of surviving is at most this same product. Some restriction therefore does not increase relative error. Apply this to optimally rescaled approximants and take a supremum.
\end{proof}

In $Y^{\bo n}$ group words on each edge by empirical distribution. For a tuple $\tau$ of types let $P_\tau$ be its probability under the independent sources, and $\mathbf m(\tau)$ the type class sizes. There are at most $(n+1)^{\sum_e|\supp p_e|}$ tuples. We have
\begin{equation}\label{types}
 \max_\tau P_\tau\Gamma_{\mathbf m(\tau)}(\mathbf r)
  \le \Gamma(Y^{\bo n};\mathbf r)
  \le\sum_\tau P_\tau\Gamma_{\mathbf m(\tau)}(\mathbf r).
\end{equation}
Indeed restriction to each consistent block is a local projection preserving the rank bounds. The projected target is a flat unit tensor times $\sqrt{P_\tau}$. Embedding one block gives the lower bound. For a unit approximant with projections $X_\tau$ the overlap is at most
$\sum_\tau\sqrt{P_\tau\Gamma_{\mathbf m(\tau)}(\mathbf r)}\norm{X_\tau}$. Use Cauchy--Schwarz and $\sum_\tau\norm{X_\tau}^2\le1$.

\begin{theorem}[Entropy substitution]\label{nonuniform}
For $r_J\le\exp(na_J+o(n))$ over $\R$ or $\C$, the fixed relative error region of $Y^{\bo n}$, for any $0<\eps<1$, equals the flat region with sizes $\lceil\exp(n\nat(p_e))\rceil$, where $\nat(p)=-\sum_a p(a)\log p(a)$. It is also the region for attaining squared correlation $\exp(-o(n))$ with the nonuniform target. Throughout this region vanishing error is possible. Exact computation has the flat exact region with sizes $|\supp p_e|^n$.
\end{theorem}
\begin{proof}
For flat targets \eqref{averaging} converts squared correlation $\exp(-o(n))$ into vanishing error with subexponential overhead. If the nonuniform problem attains such correlation, the upper bound of \eqref{types} gives a type tuple for which both $P_\tau$ and $\Gamma_{\mathbf m(\tau)}$ are $\exp(-o(n))$. Stirling's formula yields
\[
 \log P_\tau=-n\sum_e D(\tau_e\|p_e)+O(\log(n+1)),\qquad
 \log m_e(\tau)=n\nat(\tau_e)+O(\log(n+1)),
\]
where $D(q\|p)=\sum_a q(a)\log(q(a)/p(a))$. Nonnegativity of relative entropy and compactness imply $\tau_e\to p_e$ on every edge. Apply Lemma~\ref{resize} and flat averaging.

Conversely retain tuples whose letter frequencies differ from the true probabilities by at most $n^{-1/4}$. Their mass tends to one by Chebyshev's inequality. Their log sizes are uniformly $n\nat(p_e)+o(n)$. Transfer flat approximations of vanishing error by Lemma~\ref{resize}, weight the blocks by $\sqrt{P_\tau}$, and add them. There are polynomially many blocks and their errors are orthogonal. The reverse implication from fixed error to positive correlation is immediate. In the exact case an invertible diagonal map at one reader of each label removes its amplitudes.
\end{proof}

Lemma~\ref{resize} also permits changing flat alphabet sizes by factors $\exp(o(n))$ and taking $n=\lfloor\log d\rfloor$ to pass between the two scales. This reduction retains the entire budget vector and every closed cut. It does not require the flat region to be known.

\section{Fixed-error extensions via arithmetic tensor geometry}\label{sec:upgrade}
The proofs in Part I established inequalities for the price of \emph{each summand}. To pass to approximation we need one inequality in the other direction for the price of the \emph{sum}. Throughout this section $\F=\R$ or $\C$.

\subsection{From a price gap to a correlation bound}
Fix $k\ge1$ and finitely many labeled supports $P_\nu\subset\R^k$, each containing at least two distinct sites. Repetitions and overlaps of supports are allowed. For alphabet sizes $q_\nu\ge2$ put
\begin{equation}\label{labeltarget}
 S=\bigcup_\nu P_\nu,\qquad
 Y=\bigotimes_\nu\left(\sum_{a=1}^{q_\nu}
           \bigotimes_{s\in P_\nu} e_a^{(\nu,s)}\right),\qquad
 H_0(Y)=\sum_\nu\Delta(P_\nu)\log q_\nu .
\end{equation}
Take a nonempty list, so $\Delta(S)>0$, and group indices at the same site. Let $\HH_k$ denote the class of ordinary spectral systems over $\F$ on the \emph{whole} Euclidean space $\R^k$ with Euclidean distances for binary labels, in the natural-log normalization of Section~\ref{sec:price}. Thus $H(Y)=H_0(Y)$ for every $H\in\HH_k$.

The shared-label correlation theorem \cite[Theorem~8.3]{ATG}, with existence of a modular spectral $k$-flat from \cite[Theorem~5.8]{ATG}, states that for a tensor $X$ of the same format and $\gamma=\gamma(X,Y)>0$,
\begin{equation}\label{corr}
                   H_0(Y)\le \sup_{H\in\HH_k} H(X)
                                     +\Delta(S)\log \gamma^{-2}.
\end{equation}
We multiplied both the base-two prices and the logarithmic term of that theorem by $\log 2$. The proof in \cite{ATG} also uses the averaging operation of Lemma~\ref{avg}.

\begin{lemma}[Price gap and correlation]\label{upgrade}
For $Y$ as in \eqref{labeltarget}, let $X=\sum_{i=1}^m X_i$, $m\ge1$, be an ordinary sum on these same output factors. Suppose there are real numbers $G_i$ such that
\[
          \text{for every }H\in\HH_k\text{ and every }i,\qquad
                       H(X_i)\le H(Y)-G_i .
\]
Then
\begin{equation}\label{master}
        \gamma(X,Y)^2\le \sum_{i=1}^m e^{-G_i/\Delta(S)} .
\end{equation}
In particular, for $G_i\ge G$ one has
\begin{equation}\label{common}
              \boxed{\displaystyle\gamma(X,Y)^2\le
                             m\exp\left(-\frac{G}{\Delta(S)}\right)}\,.
\end{equation}
\end{lemma}
\begin{proof}
If $X=0$ or $\gamma=0$ the inequalities hold. Otherwise, for each fixed $H$, \eqref{sum} gives
\[
        H(X)\le H_0(Y)+\Delta(S)
                       \log\left(\sum_i e^{-G_i/\Delta(S)}\right).
\]
The right side is independent of $H$. Take the supremum now and substitute in \eqref{corr}. Subtract $H_0(Y)$, divide by $\Delta(S)$ and exponentiate to get \eqref{master}.
\end{proof}

The output placement is common to the sum. The auxiliary points used to prove the individual inequalities may differ, since they have been removed before \eqref{sum}. A bound for just one ordinary system, even one attaining all target label prices, would not bound the supremum in \eqref{corr}. All estimates are finite, so $m$, the gaps and the placement may depend on the dimensions.

For a normalization check, let $Y=I_n$ at two sites distance $L$ apart. Take $X_i$ to be diagonal projections onto disjoint coordinate sets of sizes $r_i>0$. Here $\Delta(S)=L$ and $G_i=L\log(n/r_i)$ because two-party spectral value is matrix rank. Both sides of \eqref{master} are $\sum_i r_i/n$. Equal ranks also give equality in \eqref{common}.

\begin{corollary}[Directional correlation bound]\label{finitecor}
In the notation of Lemma~\ref{directions}, for $m\ge1$ nonzero components with $\delta>0$,
\begin{equation}\label{power}
                    \gamma(X,T_G)^2
                   \le m\,d^{-\delta^2/(\wtW\Delta(S))}.
\end{equation}
For the internal networks of Section~\ref{sec:direction}, replace $\delta$ by half the minimum of their gains $g$.
\end{corollary}
\begin{proof}
Drop alphabets of size one. The remaining supports of the graph labels are pairs of opposite unit vectors. The cost estimates \eqref{cutgap} hold for all $H\in\HH_k$. Apply \eqref{common} with $G=\delta^2\log d/\wtW$ or $G=(\min g)^2\log d/(4\wtW)$. Adding unused sites to $S$ only weakens the bound because $\Delta$ is monotone.
\end{proof}

\subsection{Two and three cuts}
\begin{theorem}[Fixed-error regions and savings]\label{fixed}
For every fixed $0<\eps<1$ the following hold.
\begin{enumerate}
\item For two cuts, feasibility is equivalent to \eqref{circle}. Outside it the squared correlation is $d^{-\Omega(1)}$. A single open cut must attain its direct exponent.
\item For the cycle in Section~\ref{sec:cycle} with all $w_i>0$ and $a<p,b<q$,
\[
 \begin{split}
     C_2^\eps&=\min\{q+h_p(a),p+h_q(b)\},\\
     \max\{h_p(a)+h_q(b),\,W-\max(0,a-p_0,b-q_0)\}
          &\le C_3^\eps\le C_{\con}.
 \end{split}
\]
In particular $C_3^\eps=C_2^\eps$ on either plateau $a\le p_0$ or $b\le q_0$. Below the directional lower bound, the squared correlation is $d^{-\Omega(1)}$.
\item The separation of Theorem~\ref{main3}, the criterion of Theorem~\ref{construct} for $C_{\con}<C_2^\eps$ and the supremum in Theorem~\ref{maxgain} all hold against the best fixed-error pair. With $S_j^\eps=W-C_j^\eps$, the bounds \eqref{factor}, the estimates \eqref{sep} and the sharp limits in Theorem~\ref{scale} hold with $C_j^\eps,S_j^\eps$.
\end{enumerate}
\end{theorem}
\begin{proof}
In Theorem~\ref{main2} and Proposition~\ref{necessary}, each directional exclusion has a fixed positive margin at the limiting weights. The same directions give at least half that margin at all large sizes with the allowed $o(1)$ overhead. Use \eqref{power} with bounded $\wtW$, $\Delta(S)\le\pi$ and at most three components. The squared correlation tends to zero by a power, whereas a successful approximation has $\gamma^2\ge1-\eps^2$. For a single cut the result follows from the equal nonzero singular values. The linear lower bound is Corollary~\ref{linearcor}. All upper bounds are integral identities. In particular $W-C_2^\eps=\max(S_p,S_q)$ and $W-C_3^\eps\le S_p+S_q$. The same construction gives the other side of \eqref{sep}, and the difference of the bounding expressions still tends to zero. This proves the saving and optimality assertions.
\end{proof}

In particular, if the reduction in Section~\ref{sec:remove} leaves two cuts, the region is the union of the direct alternatives for the removed cuts and \eqref{circle} for the remaining pair.

\begin{corollary}[Varying parameters]\label{scalederror}
For the growing weights, rounding and integer caps in Theorem~\ref{scale}, let $M_j^\eps$ denote the least number of $D$ terms at fixed relative error. Both estimates in \eqref{vary} hold with $M_j^\eps$ in place of $M_j$, and $M_2^\eps/M_3^\eps=d^{\min(s,r)+o(1)}$.
\end{corollary}
\begin{proof}
Here the normalized deficits vanish, so a fixed-margin argument would not suffice. If $r_D\le d^{B_j-C_0\xi}$, use the actual gap \eqref{movinggap} from Lemma~\ref{moving} in \eqref{common}. It gives
\[
 \gamma^2\le 3\exp\left(-\frac{K^2q}{\pi\wtW}\right),\qquad
       \wtW=p+q+o(1),\qquad \xi=K\sqrt{q/\log d}.
\]
Choose $K^2>\pi\log(3/(1-\eps^2))$ before taking $d$ large. Then $\gamma^2<1-\eps^2$, giving the lower estimates $B_j-O_\eps(\sqrt{q/\log d})$. The exact upper bounds apply without alteration. The error $O_\eps(\sqrt{q/\log d})$ is $o(q^{-1/2})$ since $\eta<1/2$.
\end{proof}

\subsection{The two-cut ABP lower bounds}
\begin{corollary}\label{abperror}
At fixed error the two-cut lower bounds of Proposition~\ref{firstabp} and Theorem~\ref{twoabp} remain valid, with exponents $7$ and $U=q+2$, respectively. Below these exponents by any fixed amount the squared correlation is $d^{-\Omega(1)}$. The statements for total ordered width also hold for the four-variable read-once oblivious programs in Section~\ref{sec:abp}.
\end{corollary}
\begin{proof}
The middle-vertex factorization gives the same cut ranks regardless of the error. Each pair excluded by \eqref{abppairs} is outside its region in Theorem~\ref{fixed}. There are only three pairs, so the decay exponent can be chosen uniformly even if the pair changes with $d$. The ordered substitution and truncation of Section~\ref{sec:abp} preserve the coefficient comparison. No such transfer is needed in Theorems~\ref{sharpabp} and~\ref{polar}.
\end{proof}

\subsection{The relaxation at fixed error}
\begin{theorem}[Euclidean necessity]\label{relaxerror}
A representation in Definition~\ref{def:product} with correlation $d^{-o(1)}$ must satisfy
\begin{equation}\label{eucnecessary}
             V\le \max_J V_J\qquad\text{for every Euclidean placement}.
\end{equation}
If every edge crosses at most two allowed cuts, the characterization of Theorem~\ref{forest} carries over to fixed relative error whenever $\cI$ is a forest or $t_{JK}=z_{JK}$ on each edge of $\cI$. In particular, Corollary~\ref{relaxedcycle} holds at fixed relative error. For general cut families we claim only necessity of \eqref{eucnecessary}. The exact criterion \eqref{spec} quantifies over all spectral points.
\end{theorem}
\begin{proof}
First consider fixed Euclidean positions with distinct ends for every nontrivial edge. Whenever \eqref{strictprod} holds, Lemmas~\ref{fractioncost} and~\ref{upgrade} give
\begin{equation}\label{relaxpower}
 \gamma^2\le d^{o(1)}\exp\left(
            -\frac{(\beta-o(1))\log d}{\Delta(S)}\right)
          =d^{-\Omega(1)} .
\end{equation}
Here $S$ may include all fixed output positions after deleting trivial labels. A violation of \eqref{eucnecessary} implies \eqref{strictprod} independently of the fractions. Coincident endpoints can first be perturbed by a sufficiently small fixed amount preserving the strict violation, since the costs in \eqref{prices} depend continuously on distances. This proves necessity without a continuity assumption on the spectrum. Under the stated incidence and pair conditions, every case excluded by Theorem~\ref{forest} gives such a Euclidean violation, while sufficiency is exact. Apply that result also to the path $A,D,B$.
\end{proof}

The incidence hypothesis concerns the pairwise characterization, not \eqref{eucnecessary}. On $\{0,1\}^3$ join each vertex to its complement by a unit-weight edge, counting each pair once. Each of the four edges crosses all three coordinate cuts. Every pair of cuts has $t=z=2$, so applying \eqref{choice}--\eqref{allocate} would allow $x_{JK}=x_{KJ}=2\sqrt2$, giving $4\sqrt2$ at every cut. This would incorrectly exclude budget $4$ on every cut, although a direct expansion on any one of them suffices.

\begin{corollary}[Necessary fractions]\label{forcederror}
The conclusion $\max_l\lambda_{l,J}\to1$ in Proposition~\ref{count} remains valid at correlation $d^{-o(1)}$. At $(9/5,9/5,7/4)$ on the equal cycle, every relaxed representation of fixed positive correlation requires at least four summands for all large $d$. If every pair among three cuts fails the direction test strictly, fixed-error feasibility in \eqref{decomp} is equivalent to fixed-error feasibility using at most three relaxed summands.
\end{corollary}
\begin{proof}
If $\max_l\lambda_{l,J}\le1-\tau$ along a subsequence for some $\tau>0$, the positions in \eqref{forced} already give \eqref{strictprod} with gap $\beta\tau$. Apply \eqref{relaxpower} on that subsequence. At $(9/5,9/5,7/4)$ exact relaxed feasibility follows from Corollary~\ref{relaxedcycle}, since $2\sqrt{19}/5<7/4$. Every pair fails by Proposition~\ref{necessary}. Hence three distinct summands have dominant fractions tending to one. By \eqref{distancebound} in Proposition~\ref{distance}, a fourth summand is necessary. The last assertion follows by the same ambient-rank argument as after Proposition~\ref{count}, which leaves the approximant itself unchanged.
\end{proof}

\section{Cancellation and stability}\label{sec:stability}
The advantage of the third cut survives fixed error. We now quantify how large the three components must be relative to their sum.

\subsection{Necessary cancellation}
Let $Y=T_G$, $\norm{X-Y}\le\eps\norm Y$, with $0\le\eps<1$. For a nonempty proper subfamily $I$ of the allowed cuts put $X_I=\sum_{J\in I}X_J$. Let $\rho_I$ bound the attainable correlation using only the cuts in $I$ at their given ranks. Then
\begin{equation}\label{splitnorm}
    \frac{\norm{X_I}}{\norm Y}\ \ge\
    \frac{(1-\eps-(1+\eps)\rho_{I^c})_+}{\rho_I+\rho_{I^c}} .
\end{equation}
Indeed $(1-\eps)\norm Y^2\le|\ip{X}{Y}|$, and the separate inner products are bounded by $\rho_I\norm{X_I}\norm Y$ and $\rho_{I^c}\norm{X_{I^c}}\norm Y$. Use $\norm{X_{I^c}}\le(1+\eps)\norm Y+\norm{X_I}$. The denominator is positive for a successful approximation.

\begin{theorem}\label{instability}
Fix a four-cycle budget outside the union of the three two-cut regions. Every successful three-cut approximation has
\[
               \min_{J\in\{A,B,D\}}\frac{\norm{X_J}}{\norm T}
                           \ge d^{\Omega(1)} .
\]
For $0<\eps<1$, if at least one component must have norm at most $d^{o(1)}\norm T$, the feasible region is exactly that union.
\end{theorem}
\begin{proof}
For $I=\{J\}$ take $\rho_I=\sqrt{r_J/N_J}$. This is a negative power by the strict deficit below the direct exponent. For $I^c$ use the pair exclusion in Theorem~\ref{fixed}, which also gives a negative power. Apply \eqref{splitnorm} for each of the three choices. This argument is uniform over the choice of the bounded component, even if that choice varies with $d$. Conversely, the unused component in a two-cut solution has norm zero. If its identity is prescribed in advance, Proposition~\ref{deletion} gives the more precise criterion.
\end{proof}

At the unresolved point $(1,1,3.6)$ on the equal cycle, the margins in Section~\ref{sec:cycle} allow $\delta=0.07$ after accounting for the exponent errors. For dimensions $d$ we have $\wtW=4$. For $I=\{J\}$, apply \eqref{power} to $I^c$ with $m\le2$ and $\Delta(S)\le\pi$. Together with the stronger single-cut estimate for $I$, this gives
$\rho_I,\rho_{I^c}\le\sqrt2\,d^{-0.07^2/(8\pi)}$. Every component of a hypothetical approximation must have norm at least $\Omega_\eps(d^{0.07^2/(8\pi)})\norm T$.

\subsection{Multiplicative errors}
Let $Z_J=X_J/\norm{T_G}$, and let the components be multiplied by $1+\xi_J$ with centered real errors of covariance $\Sigma$. The increase in expected relative squared error is
$\tr(\Sigma G)$ with $G_{JK}=\operatorname{Re}\ip{Z_J}{Z_K}$. Indeed the cross term with the original error vanishes and the remaining expectation is the covariance paired with the real Gram matrix. For three cuts, if $\Sigma\succeq\sigma^2 P$ where $P$ projects off the all-ones vector, the increase is at least
\[
        \sigma^2\left(\sum_J\norm{Z_J}^2-\tfrac13\norm{\textstyle\sum_J Z_J}^2\right).
\]
Theorem~\ref{instability} makes this lower bound grow by a positive power for fixed $\sigma>0$. A common multiplier acts only on the sum. For independent Gaussian errors, if $\sqrt{\Sigma_{JJ}}\norm{Z_J}\to\infty$ for one $J$, the probability of any fixed relative error bound tends to zero. Condition on the other errors and project onto the real unit direction of $Z_J$. The admissible interval for a standard Gaussian has length tending to zero. Variance alone gives no such probability bound, as errors $\pm d$ of probability $1/(2d^2)$ each and zero otherwise show.

\subsection{Independent nonuniform edge labels}
Let independent edges have distributions $p_e$. By Theorem~\ref{nonuniform} the two-cut criterion \eqref{circle} uses $w_e=\nat(p_e)$ at fixed positive error. Exact computation uses $\log|\supp p_e|$ by Theorem~\ref{main2}. This can change even a single-cut exponent. For a cycle with \emph{all four edge entropies positive}, the fixed-weight conclusions of Theorem~\ref{fixed} apply with these entropy weights. The additional saving in \eqref{maxdiff} is strictly positive when $0<L_p<L_q$, and likewise with the two pairs reversed.

For instance, take any finite distribution $\mu$ with entropy $h>0$. On edges $1,3$ use $\mu$ and on $2,4$ use $\mu^{\otimes2}$, independently. At log ranks per copy $h,3h/2$ on $A,B$, vanishing error is possible at rate $h(\sqrt3+\sqrt{63}/2)$ on $D$. With at most two cuts every fixed positive tolerance below one requires rate at least $h(2+\sqrt{55}/2)$. This follows by homogeneity of the thresholds. The reduction concerns feasibility and does not assume that the components have controlled norms.

\paragraph{Zero entropy.}
A deterministic label has size one after deleting zero-probability letters. Its factor has rank one on every cut, so deletion preserves all cut ranks. If a whole opposite pair is deterministic, the corresponding adjacent cut alone has exponent zero and suffices. Otherwise, if an edge is deterministic, relabel so that $w_1=0$, $w_3=p>0$ and $q>0$. Below the direct budgets $a<p$ and $b<q$ one has
\[
                    C_3^\eps=C_2^\eps=p+h_q(b).
\]
Indeed, pass to the flat problem by Theorem~\ref{nonuniform}. The two-cut criterion for $B,D$ gives the upper bound. For the converse, in the notation of Proposition~\ref{necessary}, $X_1=0$, so the $A$ norm is always $p>a$. Choose $\norm{Y_2-Y_4}>b$ tending to $\max(b,q_0)$, with $Y_2+Y_4$ pointing along $X_3$. If $q_0=q$, the difference and sum norms are both $q$ and no limit is needed. The $D$ norm approaches $p+h_q(b)$. Every smaller $c$ therefore gives a strict simultaneous violation, and Corollary~\ref{finitecor} excludes it. Exchanging the pairs gives the other case.

For example, at entropies $(0,h,h,h)$, $h>0$, this common value is $h+\sqrt{4h^2-b^2}$. Here $L_p=0<L_q$, yet the additional saving is zero.

\subsection{The remaining four-cycle problem}\label{sec:conj}
For $w_i=1$ and $x=\max(a,b)<2$, combining \eqref{methods}, Corollary~\ref{linearcor} and Theorem~\ref{fixed} gives, over $\R$ or $\C$,
\begin{equation}\label{eqgap}
  \max\{\sqrt{4-a^2}+\sqrt{4-b^2},\,4-x\}
             \le C_3^\eps(a,b)\le 2+\sqrt{4-x^2}
                  \qquad(0\le\eps<1).
\end{equation}
The largest gap between the two displayed bounds is $4/5$. For fixed $x$ it is largest at $a=b=x$. There the lower bounds cross in the interior at $x=8/5$, and the two expressions for the gap are $2-\sqrt{4-x^2}$ to its left and $x+\sqrt{4-x^2}-2$ to its right. The first increases and the second decreases on the respective intervals. The common-direction test alone gives common exponent $4/\sqrt5$ by solving $x=2\sqrt{4-x^2}$. The elementary bound raises it to $2$, which direct expansion attains.

\begin{conjecture}\label{conjecture}
For the equal cycle at fixed relative error $0<\eps<1$ over $\R$ or $\C$, the upper bound in \eqref{eqgap} is sharp.
\end{conjecture}
Over $\R$, Proposition~\ref{tracefree} shows that restricting all four matrices to the symmetric traceless subspace preserves the exponent region for each fixed $0<\eps<1$.

At $a=b=1$ compression leaves the interval in Figure~\ref{fig:interval} unchanged. The value $c=3.6$ is feasible in the tensor-product relaxation and insufficient for universal recovery on the full scalar spaces. Whether it suffices in \eqref{decomp} remains open both for exact computation and for fixed positive error. Any successful approximation there must exhibit the cancellation quantified in Section~\ref{sec:stability}.

\clearpage
\appendix
\section{An integral polynomial for the three expansions}\label{app:cross}
We prove Lemma~\ref{poly} using the normal ordering and energy shift of \cite[Section~4]{EG} and the expansion at a collision of \cite[Section~13]{Fusion}. The essential point for Section~\ref{sec:cycle} is that the change of basis acts on just one index, so all three flattening estimates survive it. This proof uses no scalar covariance assumption from Section~\ref{sec:interp}.

\subsection{Energy cutoffs}
A state is a finite subset $I$ of the nonnegative integers. Set
\[
 h(I)=\sum_{j\in I}(j+1/2),\qquad D(B)=\#\{I:h(I)\le B\}.
\]
With $c_*$ as in Lemma~\ref{poly},
\begin{equation}\label{states}
              \log D(B)=c_*\sqrt B+O(1+B^{1/4}).
\end{equation}
To prove this, put $A_*=c_*^2/4$, $Z(s)=\prod_{j\ge0}(1+e^{-s(j+1/2)})$, and give $I$ probability $e^{-s h(I)}/Z(s)$. Occupations are independent. As $s\downarrow0$,
\[
 \log Z(s)=A_*/s+O(1),\qquad
 \E h=A_*/s^2+O(1/s),\qquad \Var h=O(s^{-3}).
\]
Use midpoint sums for $\log(1+e^{-x})$, $x/(1+e^x)$ and $x^2e^x/(1+e^x)^2$. Each has integrable absolute derivative, so the error in the integral is bounded by the mesh times its total variation. Integration by parts identifies the first two integrals. For the upper bound use $D(B)\le e^{sB}Z(s)$ at $s=\sqrt{A_*/B}$. For the lower bound take $s=\sqrt{A_*/(B-K B^{3/4})}$ with a sufficiently large fixed $K$. Chebyshev's inequality gives mass at least $1/2$ in $[B-2K B^{3/4},B]$ for large $B$. Each state in the interval has mass at most $e^{-s(B-2K B^{3/4})}/Z(s)$, giving \eqref{states}.

\subsection{Three rank bounds before the change of basis}
Use the exterior algebra over $\Z$ with orthonormal basis the states in increasing order. Let $c_j$ denote left exterior multiplication and $a_j$ signed deletion. Define
\[
 \psi(x)=\sum_{j\ge0}(c_j x^j+a_j x^{-j-1}),\qquad
 \partial^{(i)}x^b=\binom bi x^{b-i},\qquad
 Y_I(x)={:}\prod_{i\in I}^{\uparrow}\partial^{(i)}\psi(x){:}.
\]
The colons put creations to the left of deletions with permutation signs alone. The empty product is the identity. The binomial convention is the expansion of $(1+t)^b$ at zero for every integer $b$. A term of $[x^b]Y_I(x)$ changes energy by $h(I)+b$, as seen on each individual operator.

Take the first two alphabets to consist of all states of energy at most $H$ and the other two of energy at most $E$. Take half-integral cutoffs and put $N_0=\lceil H+E\rceil$, $L_*=2N_0$. Set the entry to zero if $|I|\ne |J|$. When $|I|=|J|=m$, put $h=h(I),h'=h(J),e=h(\alpha),e'=h(\beta)$. The exponent $h+h'$ is integral. Define
\begin{equation}\label{fourfield}
 \widetilde F(x)_{IJ\alpha\beta}=
   x^{N_0}(1-x)^{h+h'}\ip{\alpha}{Y_I(1)Y_J(x)\beta},
\end{equation}
initially expanded at zero. Matrix elements are taken in the integral basis.

To see that the last factor is rational, commute each deletion of the first block past creations of the second using $a_i c_j+c_j a_i=\delta_{ij}I$. Each sequence of choices of scalar contractions or signed interchanges gives a partial matching between the blocks. The undifferentiated contraction is $\sum_{r\ge0}y^{-r-1}x^r=(y-x)^{-1}$. For a matched pair $i,j$ the kernel after differentiation and setting $y=1$ is
\[
                  (-1)^i\binom{i+j}{i}(1-x)^{-i-j-1}.
\]
The sign from reordering is that of listing matched pairs first, retaining the order of the remaining fields. Moving a complete pair past a field has positive sign. The unmatched normal product has Laurent polynomial matrix entries, since its deletions must come from the input and its creations from the output. Reversing the blocks gives the same rational function expanded at infinity, after a factor $(-1)^{m^2}$. In fact reversing a pair changes the sign of its rational kernel and the sign of the ordering, which cancel.

These identities may first be formed with a mode cutoff. At any fixed exponent of $x$ the original order fixes the intermediate energy from the input and the reverse order fixes it from the output. Each such level is finite. The normal products have the finite support just described and each contraction stabilizes coefficientwise in its respective expansion. This justifies removing the cutoff, including the specialization of the first coordinate to one.

The pole order at one is at most $h+h'$. For the coefficient of $x^i$, if $(1-x)^{h+h'}$ contributes degree $l$, then the intermediate energy in the original order is
\[
              e'+h'+i-N_0-l\le i.
\]
In the reverse order it is $e-h'-i+N_0+l\le 2N_0-i$. Energies are nonnegative. There are no negative powers at zero, no powers above $L_*$ at infinity, and no other possible poles. This proves polynomiality over $\Z$.

Block the indices by $m,h,h',e,e'$. In the original order each intermediate state $s$ gives the product of
$\ip{\alpha}{Y_I(1)s}$ and $\ip{s}{Y_J(1)\beta}$ times a signed binomial coefficient. The energy of a state is fixed on each block. Thus the energy condition selects precisely the required power, so evaluation at one in these two matrix elements is valid. This is a $0$-cut factorization. Reversal exchanges $I,J$ and gives an $\infty$-cut factorization. Including all blocks and $l$ gives bounds $\poly(1+H+E)D(i)$ and $\poly(1+H+E)D(L_*-i)$ respectively. All block masks separate across either cut by fixing $m$ first and then imposing the individual restrictions.

At one the unmatched fields, before Taylor expansion, have total energy equal to the remaining exponent of $1-x$. Translation of a field of index $j$ by order $l$ replaces it by $\binom{j+l}{j}\partial^{(j+l)}\psi(1)$ and raises its energy by $l$. Normal products are alternating, so repeated indices vanish. Hence, on each block, the coefficient of $(x-1)^i$ has the form
\[
        \sum_{h(K)\le i} b_{IJ,K}\ip{\alpha}{Y_K(1)\beta},
                \qquad b_{IJ,K}\in\Z .
\]
Terms of $x^{N_0}$ can only reduce the energy available. Grouping by $K$ before counting the rank removes any dependence on the number of matchings. This gives the $1$-cut bound. If $\widetilde F_i,\widetilde G_i$ are the two sets of coefficients, then
$\widetilde G_i=\sum_{l\ge i}\binom li\widetilde F_l$. This gives the $\infty$-cut bound also at one.

\subsection{The integral inverse}
Only full matchings remain at one. Thus $\widetilde F(1)_{IJ\alpha\beta}=C_{IJ}\delta_{\alpha\beta}$, with
\[
            C_{IJ}=(-1)^{\binom m2+\sum_{i\in I}i}
                       \det\!\left[\binom{i+j}i\right]_{i\in I,j\in J}
                \qquad (|I|=|J|=m).
\]
Interleaving the two lists gives the sign $(-1)^{\binom m2}$ and permuting the partners gives the determinant. The kernel matrix is $PP^\top$ for $P_{ij}=\binom ij$, by Vandermonde's identity. Work in a finite leading section containing all occurring modes. A minor $P_{I,K}$ vanishes unless each entry of the increasing list $K$ is at most the corresponding entry of $I$, by triangularity. In particular $h(K)\le h(I)$. Cauchy--Binet on all states of cardinality $m$ and energy at most $H$ therefore gives $C$ as a row sign matrix times the restricted exterior power of $P$ times its transpose. That restricted matrix is unit lower triangular in lexicographic order. Thus $C$ is unimodular. This argument recombines all energy levels of a fixed cardinality before inversion.

Apply $C^{-1}$ on the $I$ index, then restrict the two ends of each label to the same required subalphabet. These integral maps preserve the length bounds of all four factorizations. For fixed positive $t,z$ choose the smallest half-integers $H,E$ providing enough states. By \eqref{states}, $H/M\to t^2$, $E/M\to z^2$. The bound on $D(i)$ is uniform for $0\le i\le L_*$, with log error $O(1+L_*^{1/4}+\log(2+L_*))$ including all polynomial factors. This proves Lemma~\ref{poly}.

\begin{lemma}[Uniform two-cut estimate]\label{uniform}
Put $T_0=\log d$. Suppose the two actual log sizes divided by $T_0$ are $t,z$, both bounded below by a positive constant, with $h=t+z=O(T_0^\eta)$ for fixed $\eta>0$. If $0\le x\le h$ and $y=\sqrt{2t^2+2z^2-x^2}\ge c_0h$ for fixed $c_0>0$, the two transverse exponents can be taken at most
\[
                   x+O(\sqrt{h/T_0}),\qquad y+O(\sqrt{h/T_0}).
\]
\end{lemma}
\begin{proof}
Applying \eqref{states} at the minimal cutoff and half a unit below it gives
$\sqrt{H/M}=t+O(\sqrt{h/T_0})$ and similarly for $E,z$. Split the polynomial at $\lfloor x^2M\rfloor$. For the upper segment,
\[
  \sqrt{L_*/M-x^2}
     =\sqrt{y^2+O(h\sqrt{h/T_0})}=y+O(\sqrt{h/T_0}).
\]
In either segment the log error from \eqref{states} and all polynomial factors, divided by $T_0$, is $O(\sqrt{h/T_0})$. The estimates are uniform for the stated parameters.
\end{proof}

\section{Proof of the interpolation theorem}\label{app:interpolation}
\subsection{Reduction to two triples}\label{sec:triples}
Every bivariate recovery formula works at the same costs for either eight-point space. We prove this for the larger space $\mathcal R_{\mathrm{aff}}$. Only the sides $12,23,13$ and separate collisions of one $p$ pair and one $q$ pair will be needed.

Take $z,w,p_4,q_4$ distinct and set
\[
 (p_1,p_2,p_3)=(z,z+u,z+v),\qquad
 (q_1,q_2,q_3)=(w,w+s,w+t).
\]
By the two-point pole bounds the function
\[
                  \Phi=[uv(u-v)]^{2H}[st(s-t)]^{2G}R
\]
is regular near $u=v=s=t=0$. All mixed differences are units there. Let $\Phi_*$ be its component of total degrees $4H$ in $(u,v)$ and $4G$ in $(s,t)$. Use
$S(x,y)=\Phi_*(x,1,y,1)$.

An $A$ coefficient of $S$ is $[u^iv^{4H-i}s^jt^{4G-j}]\Phi$. First take coefficients in $u,s$, keeping $v,t$ generic. The factor $u^{2H}s^{2G}$ turns the two energies into ordinary degrees. The other factors use only energies at most $i,j$. Taking the remaining coefficients is a linear operation on the other variables. For cut $B$ use coordinates $(u-v,v,s-t,t)$, so the two differences are $p_2-p_3,q_2-q_3$. Linear substitutions preserve the bidegree projection, giving $S(1+x,1+y)$. For $D$ exchange the two coordinates in each pair, giving the reversed polynomial. All first observations are at distinct centers before taking the remaining coefficients.

To evaluate $S(1,0)$, set $u=v,s=0$ after the poles have been removed. This extracts the energy-zero coefficients for $p_2p_3,q_1q_2$, leaving the factor $v^{4H}t^{4G}$. Taking these exact powers evaluates the remaining coefficient at $v=t=0$. The two collision centers can first be moved away by the center independence assumption. The result is the partial coefficient in the four remaining variables $z,p_4,w,q_4$. Taking their two energy-zero pair coefficients gives the target. These operations commute at distinct centers. If necessary, each linear functional on the remaining finite-dimensional function space is a finite combination of evaluations at generic positions, since those evaluations separate its elements.

\subsection{Upper bounds}
For the first case in Theorem~\ref{interp}, read $[x^i]S(x,0)$ on $A$ through $\lfloor a^2M\rfloor$ and on $D$ above this cutoff. The latter cost at most $2Q+\sqrt{4P^2-a^2}+o(1)$. When $H=G$, replacing $(x,y)$ by $(1-y,1-x)$ interchanges $A,B$ and preserves the bound on the reversed degrees by triangularity. Equivalently, for eight points rotate the four vertices by one step and exchange $p,q$.

In the second case take the same low coefficients at $A$. Express the rest using $[u^j]S(1+u,0)$ with $j>\lfloor a^2M\rfloor$. Write $x=\sqrt{j/M}$. If $x\ge b$ use original monomials with first degree at least $j$ and read them at $D$. Otherwise expand at $(1,1)$. At first degree $j$, take second degrees $\ell\le\lfloor(b-x)^2M\rfloor$ at $B$. Higher degrees involve only original monomials of degrees at least $j,\ell$. Their cost at $D$ is at most
\[
       \sqrt{(4P^2-x^2)_+}+\sqrt{4Q^2-(b-x)_+^2}+o(1).
\]
On $[a,\min(2P,b)]$ the main term is nonincreasing because $x/(2P)\ge(b-x)/(2Q)$. Beyond $b$ the second term is constant. This proves the upper bound $C=f+g$. In this range $C<f+2Q$ and
\begin{equation}\label{endpoint}
  4Q^2-(b-a)^2-2a^2-(C-2P)^2=(2P-f)(2g-6P-f)>0 .
\end{equation}
Since $(b-a)^2+2a^2\ge b^2$, we also have $C<2P+\sqrt{4Q^2-b^2}$. The same monotonicity in \eqref{envelope} gives the integral construction for the alternating cycle.

\subsection{An obstruction with two mixed factors}
We prove necessity on $\mathcal R_{\mathrm{M}}$, the smaller eight-point space. By Section~\ref{sec:triples}, a bivariate formula would give a formula on this space at the same costs, so the obstruction also proves bivariate necessity. We give a common calculation for the two cases. Let $\delta=0$ for part 1 with $b\le a$, and $\delta=1$ for part 2. When $H=G$ and $a<b$ in part 1 use the rotation above. Suppose the third budget is strictly below the asserted threshold. In part 1 increase $a$ slightly, also when $a=0$. In part 2 increase $a,b$ by a common factor slightly above one. Keep the strict third-budget gap and all strict hypotheses. We shall construct a function for which every allowed observation vanishes but the target is one.

Choose an even integer $k$ with $k/M$ tending to the square of the increased $a$. Take $\ell=0$ when $\delta=0$. Otherwise choose $\ell>0$ with $\ell/M$ tending to the increased $(b-a)^2$ and $\ell\le k/4$. For the rest of the proof use the finite-scale notation
\[
 \begin{gathered}
 P=\sqrt{H/M},\qquad Q=\sqrt{G/M},\qquad K=k/M,\qquad B_0=\ell/M,\\
 f=\sqrt{4P^2-K},\qquad g=\sqrt{4Q^2-B_0},\qquad C=f+g,\qquad
 n_0=fg/2+\delta K/4,\qquad n=\lfloor Mn_0\rfloor .
 \end{gathered}
\]
For $\delta=1$ we have $K<36P^2/25$, $g>3P+f/2$ for large $M$, so $g-f>2P$ and $g>19P/5$. Let $\sigma_i=(-1)^{i+1}$, $I=\{1,2\}$ and $J=\{3,4\}$. Define
\[
 \begin{split}
 X_A&=(p_1-p_2)(p_3-p_4),\qquad X_B=(p_1-p_4)(p_2-p_3),\\
 X_D&=(p_1-p_3)(p_2-p_4)=X_A+X_B .
 \end{split}
\]
Write $Y_A,Y_B,Y_D$ for the analogous expressions in $q$, and $V(p)=\prod_{i<j}(p_i-p_j)$. Set $U=X_B/X_D$, $V=Y_B/Y_D$ and
\[
 Z=\prod_{i,j=1}^4(p_i-q_j)^{\sigma_i\sigma_j},\qquad
 Z_1=\prod_{i\in I,j\in J}(p_i-q_j)^{\sigma_i\sigma_j},\qquad
 Z_2=\prod_{i\in J,j\in I}(p_i-q_j)^{\sigma_i\sigma_j}.
\]
The desired function is
\begin{equation}\label{witness}
 R=\frac{X_D^{4H}Y_D^{4G}}{V(p)^{2H}V(q)^{2G}}\,
 Z^n V^\ell\prod_{h=1}^2\big(U Z_h^{-\delta}-V^{1+\delta}\big)^{k/2}.
\end{equation}
Each mixed factor has net exponent zero in every row and column. The ratios $U,V$ also have net exponent zero at each point. The remaining factors have exponents $-2H,-2G$ at the corresponding points. The difference formula for a fractional linear map gives \eqref{mobius}.

The two mixed factors have distinct roles. They tend to one on the two pure $A$ collisions on either side. On a single $B$ cluster they supply extra vanishing, and on a single $D$ cluster they make the energy independent of the monomial. For example at $P=1,Q=2,K=1,B_0=1/4$, omitting $Z_1,Z_2$ in part 2 would require $n/M\ge fg/2+1/4$ to verify the $D$ threshold term by term at $i=0$ below. The opposite-sign cluster with two $p$ points and one $q$ point at $i=K$ would require $n/M\le7/2$. The two inequalities are inconsistent.

\subsection{Pole bounds for every subset}
For a monomial of \eqref{witness} let $Mi_1,Mi_2$ denote the numbers of choices of the first terms of the two binomials, and put
\[
       0\le i_1,i_2\le K/2,\qquad i=i_1+i_2,\qquad
                   j=B_0+(1+\delta)(K-i).
\]
Apart from the common prefactor and a scalar the monomial is
$U^{Mi}V^{Mj} Z^n Z_1^{-M\delta i_1}Z_2^{-M\delta i_2}$.
For the sets $S,T$ of $p$ and $q$ indices in a cluster use $s(S)=\sum_{h\in S}\sigma_h$. Divide all energies by $M$. Counting internal differences gives the pure contributions
\[
\begin{array}{c|ccccc}
  &0,4\text{ points}&1,3\text{ points}&A\text{ pair}&B\text{ pair}&D\text{ pair}\\ \hline
  p&0&P^2&0&i&4P^2-i\\
  q&0&Q^2&0&j&4Q^2-j .
\end{array}
\]
For instance a triple of $p$ points contains one pair of each matching, so the internal net exponent is $4H-6H$. The mixed contribution is
\begin{equation}\label{mixed}
 \frac nM s(S)s(T)-\delta i_1s(S\cap I)s(T\cap J)
                  -\delta i_2s(S\cap J)s(T\cap I).
\end{equation}
First use $n_0$ for $n/M$. For negative sign product the floor only helps. For positive product the mixed contribution stays nonnegative since $n/M\ge\delta K/2$ for large $M$. For zero product the floor has no effect. We verify the following exhaustive cases.

\begin{enumerate}
\item If either set is empty, full or an $A$ pair, both its half sums vanish. If both sets have odd size, each has just one nonzero half sum, of magnitude one. The energy is at least
\[
     P^2+Q^2-n_0=\big((g-f)^2+(1-\delta)K+B_0\big)/4>0 .
\]
\item For a $p$ pair of type $B$, $s(S)=0$ and the mixed term is at least $-\delta i$, paid for by $i$. For a $q$ pair of type $B$ with odd $|S|$, the energy is at least $P^2+B_0-\delta K/2$. With $S$ a $D$ pair it is at least $4P^2-(1+\delta)K+B_0$. Both are nonnegative in the respective parameter ranges.
\item For a $p$ pair of type $D$ and $|T|$ odd, the negative mixed term is $-2n_0+\delta i_h$ for one $h$. As $i-\delta i_h\le K-\delta K/2$, the energy is at least
\[
       4P^2+Q^2-2n_0-K+\delta K/2
           =f^2+Q^2-fg=(f-Q)^2+f(2Q-g).
\]
With the roles reversed the lower bound is
$g^2+P^2-fg-(1+3\delta/2)K$. For $\delta=0$ this is $(f-Q)^2+3(Q^2-P^2)$. For $\delta=1$ it is positive by $g-f>2P$, $g>3P$ and $K<36P^2/25$.
\item For two $D$ pairs with the same sign the energy is $C^2$. With opposite signs it is $(g-f)^2-2\delta K+2\delta i$, which is nonnegative by the same bounds.
\end{enumerate}

The mixed pairs and the pure $D$ pairs have positive energy. At a pure $A$ collision the corresponding ratio $U$ or $V$ becomes one, the two rows or columns of $Z$ cancel, and the mixed subproduct involving this pair cancels too. The pure prefactor after taking the leading coefficient reduces to an inverse power of the remaining pair difference. At a pure $p$ pair of type $B$ only $i=0$ contributes at energy zero, so no $Z_h$ remains and the two rows of $Z$ cancel. At a pure $q$ pair of type $B$ the leading coefficient vanishes when $\ell>0$ and the same argument with the roles exchanged works when $\delta=0$. This proves the required center independence. At the target $U=0,V=1$, the mixed factors cancel and the sign is $(-1)^k=1$. The target coefficient is one.

\subsection{Costs of observations}
We check either side of each cut. Factors between distinct clusters are units with nonnegative Taylor degrees in the independent small parameters. After a monomial's initial degrees have been removed these factors can only increase costs. Two cases on $A$ use cancellation in the full expression before the termwise bounds.

\paragraph{Cut $A$.}
For the four points in a single cluster or for the two pure pairs at distinct centers, $U,V,Z_1,Z_2$ all tend to one. In the first case the cross terms in $Z^n$ have total internal exponent zero. In the second they are regular units. In either case the two binomial factors in \eqref{witness} vanish to total order at least $k$ after factoring out the pure poles. The cost is at least $\sqrt K$, since the sum of square roots dominates the square root of the sum. For two mixed pairs the cost is at least $2\sqrt{P^2+Q^2-n_0}\ge\sqrt K$. For a triple and a singleton the like pair in the triple is of type $A$ and the mixed term vanishes. This gives at least $2P$. At least two singletons also suffice.

\paragraph{Cut $B$.}
The two pure pairs cost $\sqrt i+\sqrt j$. This is concave in $i$, and the endpoints give at least $\sqrt K+\sqrt{B_0}$ since $B_0=0$ for $\delta=0$ and $B_0\le K/4$ otherwise. In one four-point cluster the mixed term is $\delta i$, giving energy
$(1+\delta)i+j=B_0+(1+\delta)K$, enough by the same comparison. Two mixed pairs suffice by the bound on $A$ when $\delta=0$, and cost at least $2P$ when $\delta=1$. Two singletons suffice since $\sqrt K+\sqrt{B_0}<2P$.

For a triple with two $p$ points, the mixed term is at least $-\delta i$, so a triple and the remaining $q$ singleton cost at least $2Q$. With two $q$ points the cost is at least
\[
                P+\sqrt{P^2+B_0-\delta K/2}\ge \sqrt K+\sqrt{B_0}.
\]
For $\delta=1$, if the right side exceeds $P$, squaring reduces this to
$2P(\sqrt K+\sqrt{B_0})\ge 3K/2+2\sqrt{KB_0}$. For $z=\sqrt{B_0/K}\le1/2$ we have $(3/2+2z)/(2+2z)\le5/6$, and $\sqrt K<6P/5$.

\paragraph{Cut $D$.}
One cluster has energy $C^2$ before rounding. Two pure pairs cost
\[
             \sqrt{4P^2-i}+\sqrt{g^2-(1+\delta)K+(1+\delta)i}.
\]
The minimum occurs at an endpoint by concavity. At $i=K$ the value is $C$. At $i=0$ the required comparison follows from \eqref{endpoint} for $\delta=1$, and for $\delta=0$ from
$2P-\sqrt{4P^2-K}\ge 2Q-\sqrt{4Q^2-K}$.
Each mixed pair has energy at least
$P^2+Q^2+n_0-\delta K/2=(C^2+(1-\delta)K+B_0)/4$.
For one pair and two singletons, use the two-pure-pair bound if the pair is pure, since resolving the other pure pair into singletons cannot decrease its cost. For a mixed pair use $P+Q\ge C/2$. Four singletons also suffice.

A triple with two $p$ points has positive mixed contribution $2n_0-\delta i_h$. Including the singleton gives at least
\[
               \sqrt{f^2+Q^2+fg}+Q\ge f+g.
\]
For a triple with two $q$ points use $(1+\delta)i-\delta i_h\ge0$. Its energy is at least
$g^2+P^2+fg-(1+\delta/2)K$. Subtracting $(C-P)^2$ leaves
\[
        (2P-f)\big(f+g-(1+\delta/2)(2P+f)\big)\ge0.
\]
For $\delta=0$ use $g=2Q\ge2P$. For $\delta=1$ this is the last inequality of \eqref{interprange}. The singleton contributes $P$.

Finally rounding $Mn_0$ down changes each normalized energy by at most $4/M$. Nonnegativity has already been checked. By $|\sqrt x-\sqrt y|\le\sqrt{|x-y|}$ the loss per observation is at most $8/\sqrt M$. The increases of the original thresholds left a fixed strict margin on all three cuts. Every admissible observation thus vanishes for large $M$. The target is one, proving Theorem~\ref{interp}.

\subsection{Covariance of fixed-energy fermionic correlations}\label{sec:wick}
We give an example that explains the distinction after Theorem~\ref{interp}. At the eight sites $z_r$ take basis states $I_r$ of energies $h_r=\sum_{i\in I_r}(i+1/2)$, with four energies $H$ and four $G$. The vacuum correlation of \cite[Section~13.1, equation (13.1)]{Fusion} is the Pfaffian $R(z)=\operatorname{Pf}K$ of the skew matrix indexed by $(r,i)$, $i\in I_r$, in site order and then increasing mode order. Its same-site blocks are zero, and for $r\ne s$,
\[
   K_{(r,i),(s,j)}=
       \frac{(-1)^j\binom{i+j}{i}}{(z_s-z_r)^{i+j+1}} .
\]
The kernel in Appendix~\ref{app:cross} differs by an overall minus sign per contraction. This multiplies all perfect matchings by the same sign.

Each product in the matching expansion is translation invariant and homogeneous of degree $-\sum_r h_r$. For any cluster, an internal contraction uses exactly the energies of the two matched modes. The total pole order is therefore at most the cluster weight. In a two-point collision, a term of energy zero requires every mode at those two points to be matched internally. Its leading coefficient is independent of the center. These correlations consequently belong to $\mathcal R_{\mathrm{aff}}$.

They need not belong to $\mathcal R_{\mathrm{M}}$. Set $I_r=\{0,2\}$ at every site, so $H=G=3$, and take $z=(1,2,\ldots,8)$ and $\phi(x)=-1/x$. Equation~\eqref{mobius} would imply
\[
                       R(\phi(z))=(8!)^6R(z).
\]
All denominators are invertible modulo $17$. The following residues contradict the identity over $\mathbb Q$ and hence over $\C$.
\[
          R(z)\equiv1,\qquad R(\phi(z))\equiv14,\qquad
          (8!)^6R(z)\equiv16\pmod{17}.
\]

Here is a short verification. List the eight modes of index zero first and then the eight of index two, preserving site order within each group. This permutation has $28$ inversions. In each step, for a nonzero pivot $c$, use the identity
\[
 \operatorname{Pf}\begin{pmatrix}
       0&c&u^\top\\ -c&0&v^\top\\ -u&-v&D
   \end{pmatrix}
     =c\,\operatorname{Pf}\left(D+\frac{vu^\top-uv^\top}{c}\right),
\]
obtained by simultaneous row and column elimination with determinant one. In the indicated order the successive pivots modulo $17$ are
\[
 \begin{array}{c|rrrrrrrr}
             &1&2&3&4&5&6&7&8\\ \hline
     z       &1&11&7&4&3&3&13&4\\
     \phi(z) &2&13&6&3&15&4&11&2
 \end{array}
\]
and their products give the first two residues.

The failure persists at arbitrarily large energies. For an integer $s\ge0$ use the state $\{0,m\}$ at every site, with $m=2\sum_{j=0}^{16s}17^j$ and $H=G=m+1$. Then $m\equiv2\pmod{16}$ and
\[
      (1+x)^{2m}\equiv\prod_{j=0}^{16s}(1+x^{17^j})^4\pmod{17}.
\]
The base-$17$ digits of $m$ are all two, so the coefficient of $x^m$ is
$\binom{2m}{m}\equiv6^{16s+1}\equiv6\pmod{17}$. All differences are nonzero modulo $17$, so their powers depend only on the exponent modulo $16$. Both matrices and the predicted multiplier $(8!)^{2(m+1)}$ thus have the same residues as before. This shows why a pointwise M\"obius law cannot be assumed for general basis states. It does not supply a lower bound on recovery restricted to the span of their correlations.

\section*{Computational checks and use of software}
The ancillary file \texttt{anc/verify.py} checks the three expansions by integer arithmetic and tests finite instances of the cut inequalities, cluster bounds, scope conditions and ABP constructions. It also reproduces the covariance calculation in Section~\ref{sec:wick}. The proofs do not rely on numerical tests.

The authors formulated the research questions, established the overall research direction, and guided the development of the main mathematical ideas. OpenAI Codex was used to assist in developing the constructions and proofs, preparing the verification code, and drafting and revising the manuscript.

\end{document}